\pdfoutput=1
\documentclass[letterpaper,journal]{IEEEtran}

\usepackage{amsmath,amssymb,amsthm,mathtools}
\usepackage{array,booktabs,microtype,cite,xcolor,tikz}
\PassOptionsToPackage{hyphens}{url}
\usepackage{url,hyperref}

\definecolor{primary}{RGB}{15,41,66}
\definecolor{accent}{RGB}{11,87,208}
\hypersetup{colorlinks=true,linkcolor=primary,citecolor=accent,urlcolor=accent,
  pdftitle={Finite-Horizon Observability and Streaming Complexity of Softmax Attention},
  pdfauthor={Jun He and Deying Yu}}
\allowdisplaybreaks[2]

\newtheorem{theorem}{Theorem}
\newtheorem{proposition}[theorem]{Proposition}
\newtheorem{corollary}{Corollary}
\newtheorem{lemma}{Lemma}
\newcolumntype{L}[1]{>{\raggedright\arraybackslash}p{#1}}
\newcommand{\R}{\mathbb R}
\newcommand{\Q}{\mathcal Q}
\newcommand{\K}{\mathcal K}
\newcommand{\A}{\mathcal A}
\newcommand{\norm}[1]{\left\lVert #1\right\rVert}
\newcommand{\clip}{\operatorname{clip}}
\newcommand{\round}{\operatorname{round}}
\newcommand{\B}{\mathfrak B}
\newcommand{\parhead}[1]{\par\smallskip\noindent\textbf{#1}\ }

\title{Finite-Horizon Observability and Streaming Complexity of Softmax Attention}
\author{Jun~He and Deying~Yu%
\thanks{OpenKedge Research (\{junhe,deying\}@openkedge.io).}}
\begin{document}
\maketitle

\begin{abstract}
Softmax attention can conceal the partition mass of a history even when that
mass affects every subsequent comparison with new tokens. We characterize
the distinguishability of attention histories sharing the same constant
output under common physical suffixes of at most \(H\) tokens. The resulting
metric depends on the set of attainable suffix masses, and at short horizons
it reduces exactly to a distance between transformed partition masses. On a
public finite dictionary of \(m\) orthogonal unit keys plus a zero key, with
\(L\) cyclic rounds and a free clock, we characterize the worst-case retained
bits needed for joint all-prefix accuracy uniformly over a Euclidean query
ball. Our query-ball decoder represents each prefix state using at most
\(m+1\) dictionary atoms with positive weights summing to the prefix length.
At fixed dictionary size, normalized error tolerance, and failure
probability, deterministic memory grows logarithmically in \(\min\{L,H\}\),
whereas randomized memory grows triple-logarithmically. Uniform randomized
matching extends to a slow-growth regime in which \(m\) is at most a small
constant multiple of \(\sqrt{\log\log\min\{L,H\}}\) for large horizons.
The lower bound embeds short parallel-counting instances across geometric
epochs and conditions on past outcomes; the upper bound stops sampling once
the prefix mass outweighs every permitted suffix. By contrast, for terminal
accuracy alone, a sufficiently short suffix budget permits zero retained
bits, and when the suffix budget reaches the round count (\(H\ge L\)),
randomized terminal memory is horizon-independent at fixed parameters.
\end{abstract}


\section{Introduction}
\label{sec:introduction}

\IEEEPARstart{T}{wo} attention histories can return the exact same normalized
vector at every query while responding differently once a common suffix of new
tokens is appended. The discrepancy occurs because softmax attention mixes the
old history with the new suffix according to their relative \emph{partition
masses} (the denominators summing exponential key--query scores): a heavier
history dilutes the suffix more strongly than a lighter one. The
append-observational geometry of He and Yu~\cite{cast1} formalizes this
phenomenon and provides finite-mass witnesses for continuous representation
lower bounds. In a digital streaming model, however, the maximum permitted
suffix length \(H\) controls how much of the hidden partition mass can
actually be exposed---and hence how many bits a streaming summary must retain.

Histories whose tokens all share the same public value vector isolate this
hidden-mass effect cleanly. On such \emph{constant-output} histories, the
current normalized attention output is already known publicly and needs zero
retained bits, so any streaming memory cost comes solely from what future
suffixes of length at most \(H\) can reveal about the partition mass. For
general histories with varying values, Lemma~\ref{lem:arbitrary} decomposes
the suffix-continuation error into two parts: the empty suffix already exposes
any error in the current normalized output for every \(H\), whereas nonempty
suffixes expose discrepancies in the partition mass. Because each appended
token contributes bounded exponential weight, once a history becomes long
enough that its partition mass outweighs the maximum possible mass of any
\(H\)-token suffix by a factor proportional to \(1/\eta\) (where \(\eta\) is
the normalized error tolerance), the mass discrepancy becomes negligible. On
constant-output histories, this saturation cutoff allows a public zero-bit
terminal decoder even when earlier prefixes require memory; by contrast,
variable historical values can require growing memory already at \(H=0\)
(Sec.~\ref{sec:auxcount}).

\parhead{Clock and accounting.}
In position-aware autoregressive serving, a runtime routinely supplies a
sequence's logical token position to every attention head and layer; for
instance, Attention Matching retains logical length after cache compaction to
preserve rotary position indices~\cite[Sec.~2]{attentionmatching}. We model
this position as a shared, read-only exact clock and count only the
stream-dependent state retained by the attention summary. Charging the clock
itself adds \(\lceil\log(T+1)\rceil\) bits once per sequence of \(T\) tokens.
Without a clock, an autonomous tracker over \(m\) key populations can either
store the clock directly or maintain capped relative counters in
\(O(m\log\log(T+2))\) bits at fixed accuracy and confidence
(Sec.~\ref{sec:randomized}). Throughout, our triple-logarithmic rates count
retained registers; live arithmetic scratch, query evaluation, and output
precision are accounted for separately.

\parhead{Main results.}
Our central model uses the public dictionary \(\{0,e_1,\ldots,e_m\}\)
consisting of the zero key and \(m\) orthogonal unit keys. A stream proceeds
in \(L\) cyclic rounds of \(m\) tokens (one slot per key population, total
length \(T=mL\)), where every historical token carries the same public value
vector of Euclidean norm \(M\), while appended suffix tokens may take any
value vector of norm at most \(M\). Queries range over the Euclidean ball of
radius \(\rho=\ln(m+1)\). For \(L,H\ge1\), with a free clock and physical
suffixes of at most \(H\) tokens, the optimal worst-case retained bits for
joint all-prefix accuracy---within Euclidean output error \(M\eta\) at fixed
\(m\), normalized tolerance \(0<\eta\le1/256\), and failure probability
\(0<\delta<1/2\)---are
\[
\Theta\big(m\log(1+\Lambda)\big)\quad\text{and}\quad\Theta\big(mg(\Lambda)\big),
\qquad \Lambda=\min\{L,H\},
\]
for deterministic and randomized tracking, respectively, where
\[
g(x)=1+\log\big(1+\log(1+\log(1+x))\big)
\]
is a regularized triple logarithm. A single success event covers every prefix,
every query in the ball, and every permitted physical suffix.
Corollary~\ref{cor:ball} realizes every decoded state on the original key
dictionary using at most \(m+1\) positively weighted atoms summing to the
prefix length, obtained by clipping each population estimate to its public
slot capacity and assigning the remaining weight to the zero key.

For growing dictionaries, Corollary~\ref{cor:uniform} shows that the
randomized strong-tracking rate holds uniformly in \((m,L,H)\) whenever \(m\)
is at most a sufficiently small constant multiple of
\(\sqrt{\log\log\Lambda}\) and \(\Lambda\) is sufficiently large (expressed
explicitly via the number of available dyadic scales in
Sec.~\ref{sec:uniform}); the sharp rate when \(m\) grows as a fixed power of
\(\log\Lambda\) remains open. For terminal accuracy alone, both deterministic
and randomized complexities drop to zero once \(L/H\) is sufficiently large---even
along sequences where both strong-tracking costs grow unboundedly---whereas at
the full count scale (\(H\ge L\)), deterministic terminal memory remains
logarithmic while randomized terminal memory becomes horizon-independent at
fixed parameters.

Theorem~\ref{thm:auxcount} gives the same logarithmic deterministic and
triple-logarithmic randomized retained-memory laws for joint additive
population tracking with a free clock and error proportional to elapsed time.

\parhead{Contributions and organization.}
Specifically, our analysis proceeds in four stages:
\begin{itemize}
\item \emph{Finite-horizon observation geometry (Sec.~\ref{sec:geometry}).}
  We establish the exact physical observation metric on constant-output states
  (Theorem~\ref{thm:geometry}) and its general-output extension
  (Lemma~\ref{lem:arbitrary}), identify the discrete optimizer over attainable
  suffix masses, prove a budgeted common-append law replacing fixed-budget
  nonexpansiveness (Proposition~\ref{prop:budget}), and derive a sharp
  zero-bit public decoding radius at short horizons
  (Proposition~\ref{prop:radius}).
\item \emph{Deterministic streaming complexity (Sec.~\ref{sec:deterministic}).}
  We match saturating population counters (Theorem~\ref{thm:saturation}) with
  a deterministic lower bound via linear mass inversion
  (Theorem~\ref{thm:inverse}) and Wang's layered parallel-counting
  theorem~\cite{wang} (Theorem~\ref{thm:matched}). A Varah diagonal-dominance
  bound transfers the lower bound to low-coherence dictionaries in logarithmic
  key dimension (Sec.~\ref{sec:coherence}), complemented by positive
  saturating accumulators for general finite probe grids
  (Theorem~\ref{thm:positive}).
\item \emph{Randomized strong tracking and lower bounds
  (Secs.~\ref{sec:randomized}--\ref{sec:random-lower}).}
  Geometric-epoch subsampling with a maximal martingale bound yields a shared
  all-prefix population estimator (Lemma~\ref{lem:population}) and a
  cutoff-based physical tracker (Theorem~\ref{thm:randomcap}). In the reverse
  direction, freezing transition kernels converts Wang's width bound into a
  conditional failure floor (Lemma~\ref{lem:floor}), which is amplified across
  independent dyadic epochs via two-suffix count recovery
  (Lemma~\ref{lem:embedding} and Theorem~\ref{thm:repeated}).
\item \emph{Common-dictionary separation, continuous ball, and counting
  corollaries (Secs.~\ref{sec:separation}--\ref{sec:related}).}
  We combine these bounds on the moderate-score dictionary
  (Theorem~\ref{thm:separation}), extend them uniformly to the full Euclidean
  query ball without a query union bound (Corollary~\ref{cor:ball}) and to
  slowly growing dictionaries (Corollary~\ref{cor:uniform}), contrast strong
  tracking with terminal
  accuracy (Sec.~\ref{sec:terminal}), and situate all regimes against prior
  streaming and attention work (Sec.~\ref{sec:related}).
\end{itemize}

\section{Model and Notation}
\label{sec:model}

\parhead{Attention states and suffix distances.}
Let \(M>0\) and \(d_k,d_v\ge1\), and let \(\Q,\K\subset\R^{d_k}\) be nonempty
compact query and key domains with maximum inner-product magnitude
\(\rho=\sup_{q\in\Q,k\in\K}|q^\top k|\). A nonempty prefix of \(t\) tokens
\((k_1,v_1),\ldots,(k_t,v_t)\) with \(k_j\in\K\) and \(v_j\in\R^{d_v}\)
satisfying \(\norm{v_j}_2\le M\) induces the unnormalized state
\(S_t=(N_t,D_t)\), where
\[
N_t(q)=\sum_{j\le t}v_j e^{q^\top k_j},\qquad
D_t(q)=\sum_{j\le t}e^{q^\top k_j}
\]
are the weighted value sum and \emph{partition mass} at query \(q\in\Q\).
More generally, an \emph{admissible pair} \(S=(N,D)\) consists of continuous
maps \(N:\Q\to\R^{d_v}\) and \(D:\Q\to(0,\infty)\) satisfying
\(\norm{N(q)}_2\le MD(q)\) for all \(q\in\Q\).

If a physical suffix \(X\) consists of \(h\) tokens from \(\K\) with value
norms at most \(M\), its mass and mean value at query \(q\) are
\(s=\sum_{j\le h}e^{q^\top k_j}\) and
\(g=s^{-1}\sum_{j\le h}v_j e^{q^\top k_j}\) whenever \(s>0\). Appending
\(X\) to \(S\) adds its numerator and denominator sums to \((N,D)\); we denote
this updated state by \(S+X\), whose normalized attention response is
\[
F_{s,g}(S;q)=\frac{N(q)+sg}{D(q)+s}.
\]
For the empty suffix (\(h=0\)), set \(s=0\) and
\(F_{0,\cdot}(S;q)=N(q)/D(q)\). Fix a nonnegative integer suffix horizon
\(H\). At each query \(q\in\Q\), the \emph{finite-horizon physical distance}
between two admissible pairs \(S,\hat S\) is the worst-case Euclidean
response gap over all permitted physical suffixes of at most \(H\) tokens:
\[
d_H(S,\hat S;q)=\sup_{|X|\le H}
  \norm{F_{s,g}(S;q)-F_{s,g}(\hat S;q)}_2,
\]
and the uniform distance is \(d_H(S,\hat S)=\sup_{q\in\Q}d_H(S,\hat S;q)\).
For comparison, the \emph{relaxed distance} \(d_{\rm app}(S,\hat S)\) takes
the same query supremum while allowing any real mass \(s\ge0\) and any mean
vector \(\norm{g}_2\le M\) at each query (so \(d_H\le d_{\rm app}\)).
Throughout our main results, suffix keys may be chosen arbitrarily from \(\K\)
with repetition, and each suffix value may be any vector in the Euclidean ball
of radius \(M\); in particular, both \(+Mu\) and \(-Mu\) are permitted for a
fixed public unit vector \(u\in\R^{d_v}\). Except for the variable-value
boundary example in Sec.~\ref{sec:auxcount}, we focus on \emph{constant-output
histories} in which every historical token carries value \(v_j=Mu\), so
\(N_t(q)/D_t(q)=Mu\) at every query.

\parhead{Online model and retained state.}
A deterministic or randomized streaming algorithm processes one token per
step, updating a finite retained state \(Z_t\) (using fresh private coins at
each update if randomized). A read-only decoder maps the current retained
state and public parameters to an admissible pair \(\hat S_t\) (again with
fresh coins if randomized). Neither updates nor decoders may access earlier
outputs unless that information is stored in \(Z_t\) or supplied by a new
token. In the \emph{clocked} model, both updates and decoders receive the
exact prefix index \(t\) as read-only input; in the \emph{autonomous} model,
they receive no elapsed-time input. Both models may know the total horizon
\(T\) in advance, and a terminal decoder at declared time \(T\) may use it.

We count every retained stream-dependent bit in \(Z_t\), including any seeds,
counters, or dynamic layout metadata carried across updates: a \(B\)-bit
retained state has at most \(2^B\) configurations at each public time. Live
arithmetic scratch space is separate from retained state; charging the
read-only clock itself adds \(\lceil\log(T+1)\rceil\) bits. Public probe
dictionaries, finite input alphabets, and fixed numerical parameters are
read-only. For finite-bit algorithms, we specify fixed-point or symbolic
arithmetic; when inputs are ideal real numbers, table-free numerical
implementations require certified kernel-weight approximations to a stated
tolerance. Throughout the paper, \(\log\) denotes the base-two logarithm and
\(\ln\) denotes the natural logarithm.

\parhead{Complexity objectives.}
Let \(\eta>0\) denote the normalized error tolerance (corresponding to
Euclidean output error \(M\eta\)) and \(\delta\in(0,1/2)\) the failure
probability. Write
\(\B_{\mathrm{phys}}^*(T,H,d_k,d_v,\rho,\eta,\delta;\mathcal F,\mathsf{mode})\)
for the minimum worst-case retained bits over all algorithms on a public
history family \(\mathcal F\) in a specified mode, abbreviated \(B_{\rm det}^*\)
or \(B_{\rm rand}^*\) when the remaining parameters are clear from context;
lower bounds on \(\mathcal F\) automatically apply to any larger family
containing \(\mathcal F\). For each fixed history in \(\mathcal F\), a
\emph{terminal} randomized guarantee requires
\(\Pr[d_H(S_T,\hat S_T)\le M\eta]\ge1-\delta\), whereas \emph{strong
tracking} requires the joint all-prefix event
\[
\Pr\!\left[\max_{1\le t\le T}d_H(S_t,\hat S_t)\le M\eta\right]\ge1-\delta .
\]
In both guarantees, the query and suffix suprema lie inside the probability
event. For adaptive streams, the guarantee holds against every predictable
policy whose next token depends on previous outputs and states before the
fresh coins for that step are drawn. Deterministic guarantees hold pathwise.

\section{Finite-Horizon Observation Geometry}
\label{sec:geometry}

We first characterize how well physical suffixes of length at most \(H\) can
distinguish two attention states, reducing the problem to optimization over
the set of attainable suffix masses. At a fixed query \(q\in\Q\), define the
attainable suffix-mass set
\[
\A_H(q)=\left\{\sum_{j=1}^h e^{q^\top k_j}:
               0\le h\le H,\ k_j\in\K\right\}.
\]
Because \(\K\) is compact, \(\A_H(q)\) is a compact subset of \([0,\infty)\)
containing \(0\). Its largest element is \(s_{\max}(q)=Hw_{\max}(q)\), where
\(w_{\max}(q)=\max_{k\in\K}e^{q^\top k}\). For \(s\ge0\) and \(D,\hat D>0\),
define the suffix weight fraction \(r_s(D)=s/(D+s)\) and the fraction gap
\(f_{D,\hat D}(s)=|r_s(D)-r_s(\hat D)|\). Where \(q\) is fixed, we suppress
the argument \(q\) from \(N,D,\hat N,\hat D,s_{\max},w_{\max}\).

\begin{theorem}[Attainable suffix masses]
\label{thm:geometry}
Fix a query \(q\in\Q\). If \(N/D=\hat N/\hat D=Mu\) at \(q\), then
\begin{equation}
d_H(S,\hat S;q)
 =2M\max_{s\in\A_H(q)}
 \frac{s|D-\hat D|}{(D+s)(\hat D+s)}.
\label{eq:physical}
\end{equation}
When \(D\ne\hat D\), the unconstrained maximizer over \(s\ge0\) is the
geometric mean \(s_*=\sqrt{D\hat D}\), and an attainable optimum in
\(\A_H(q)\) is the better of the largest attainable mass at most \(s_*\) and
the smallest attainable mass at least \(s_*\) (omitting an empty side). In
particular, if \(s_{\max}\le s_*\), then
\(d_H(S,\hat S;q)=2M|\Phi_H(D)-\Phi_H(\hat D)|\) with \(\Phi_H=r_{s_{\max}}\).
\end{theorem}
\begin{proof}
Because \(N/D=\hat N/\hat D=Mu\), writing
\(F_{s,g}(S;q)=Mu+r_s(D)(g-Mu)\) gives response difference
\((Mu-g)(r_s(\hat D)-r_s(D))\). For each positive attainable mass
\(s\in\A_H(q)\), setting every suffix value to \(-Mu\) attains the maximum
norm \(\norm{Mu-g}_2=2M\), yielding \eqref{eq:physical}. Differentiating
\(s/((D+s)(\hat D+s))\) with respect to \(s\) gives numerator \(D\hat D-s^2\),
so the objective increases strictly on \([0,s_*]\) and decreases strictly on
\([s_*,\infty)\); this implies both the two-sided bracketing rule and the
short-horizon formula for \(s_{\max}\le s_*\). Finally, \(D=\hat D\) or
\(H=0\) yields zero distance.
\end{proof}

The same set of attainable masses yields an exact formula when the two
current normalized outputs differ, in which case the empty suffix already
measures their current discrepancy.

\begin{lemma}[Arbitrary normalized outputs]
\label{lem:arbitrary}
At a fixed query \(q\in\Q\), let \(F=N/D\), \(\hat F=\hat N/\hat D\),
\(\alpha_s=D/(D+s)\), and \(\hat\alpha_s=\hat D/(\hat D+s)\). Then
\[
d_H(S,\hat S;q)=\max_{s\in\A_H(q)}
\left(\norm{\alpha_sF-\hat\alpha_s\hat F}_2
       +M|\alpha_s-\hat\alpha_s|\right).
\]
Putting \(e=\norm{F-\hat F}_2\) and
\(\Delta=\max_{s\in\A_H(q)}|\alpha_s-\hat\alpha_s|\), we have
\(\max\{e,M\Delta\}\le d_H(S,\hat S;q)\le e+2M\Delta\).
\end{lemma}
\begin{proof}
For each positive \(s\in\A_H(q)\), choosing a single common value vector
across all suffix tokens realizes every mean \(g\) with \(\norm g_2\le M\).
The response difference is \(y+(\hat\alpha_s-\alpha_s)g\), where
\(y=\alpha_sF-\hat\alpha_s\hat F\). By the triangle inequality, its maximum
Euclidean norm over \(\norm g_2\le M\) is \(\norm y_2+M|\alpha_s-\hat\alpha_s|\),
attained by aligning \((\hat\alpha_s-\alpha_s)g\) with \(y\) (and directly
when \(y=0\) or \(s=0\)). Expanding
\(y=\alpha_s(F-\hat F)+(\alpha_s-\hat\alpha_s)\hat F\) and using
\(\alpha_s\le1\) and \(\norm{\hat F}_2\le M\) yields the upper bound
\(e+2M\Delta\). The empty suffix (\(s=0\)) gives the lower bound \(e\), while
a mass attaining \(\Delta\) gives \(M\Delta\).
\end{proof}

Lemma~\ref{lem:arbitrary} highlights why constant-output histories behave
differently from general ones: although the mass term \(2M\Delta\) vanishes
when \(D,\hat D\) grow large relative to \(s_{\max}\), the current-output
error \(e\) remains observable even at \(H=0\). The public zero-bit cutoff
used for saturation below therefore relies on knowing the historical output
\(Mu\).

\parhead{Approximation around the unconstrained optimum.}
Return now to the constant-output setting of Theorem~\ref{thm:geometry}.
In general---and in particular when \(s_{\max}>s_*\)---the physical distance
\eqref{eq:physical} is bounded above by its relaxed value at \(s_*\), namely
\(2M(\sqrt{\hat D/D}-1)/(\sqrt{\hat D/D}+1)\) (written for \(\hat D>D\)).
When \(D\ne\hat D\), every positive attainable mass \(s\in\A_H(q)\) certifies a
quantitative fraction of that relaxed optimum. Setting \(c=s/s_*\) and
\(z=\sqrt{\hat D/D}\) (so \(D=s_*/z\) and \(\hat D=s_*z\)) and using
\(z/(1+z)^2\le1/4\) gives
\begin{equation}
\frac{f_{D,\hat D}(s)}{f_{D,\hat D}(s_*)}
 =\frac{c}{c+(c-1)^2z/(1+z)^2}
 \ \ge\ \frac{4c}{(1+c)^2}.
\label{eq:roundmass}
\end{equation}
When \(w_{\max}\le s_*\le Hw_{\max}\), repeating a maximum-weight key
\(\lceil s_*/w_{\max}\rceil\) times gives \(c\in[1,2)\) and thus a factor of
at least \(8/9\) in \eqref{eq:roundmass}; if \(s_*<w_{\max}\), one copy gives
the same bound with \(c=w_{\max}/s_*\), while the two-sided bracketing rule
may leverage smaller attainable masses. More generally, rescaling any \(s>0\)
to \(cs\) multiplies \(f_{D,\hat D}(s)\) by
\(c(D+s)(\hat D+s)/[(D+cs)(\hat D+cs)]\), which is at least \(\min\{c,1/c\}\).
Consequently, retaining one attainable mass representative per nonempty
dyadic bin \([2^j,2^{j+1})\) always certifies at least half the physical
optimum.

In the short-horizon regime \(s_{\max}\le l\), the single coordinate
\(\Phi_H=r_{s_{\max}}\) is exact throughout any mass interval \([l,U]\).
In particular, whenever \(D,\hat D\ge s_{\max}\),
\[
\frac{Ms_{\max}|D-\hat D|}{2D\hat D}
 \le d_H(S,\hat S;q)
 \le \frac{2Ms_{\max}|D-\hat D|}{D\hat D}.
\]
Thus a short suffix budget obscures even a constant relative discrepancy once
historical masses are large. Conversely, testing only the largest mass
\(s_{\max}\) does not suffice in general: with unit weights, \(D=1\), and
\(\hat D=4\), the attainable mass \(s=2\) witnesses a gap of \(2M/3\) for all
\(H\ge2\), whereas evaluating at \(s_{\max}=H\) yields a gap tending to zero
as \(H\to\infty\).

\begin{proposition}[Identifiability and suffix budgets]
\label{prop:budget}
Under the value and key permissions of Sec.~\ref{sec:model}, \(d_H\) is a
metric on admissible pairs for every \(H\ge1\). Moreover, appending any
permitted physical suffix \(X\) of length \(h\) obeys the budgeted append law
\begin{equation}
d_H(S+X,\hat S+X)\le d_{H+h}(S,\hat S),
\label{eq:budget}
\end{equation}
whereas fixed-\(H\) nonexpansiveness (\(d_H(S+X,\hat S+X)\le d_H(S,\hat S)\))
can fail.
\end{proposition}
\begin{proof}
Symmetry, nonnegativity, and the triangle inequality follow pointwise from
the Euclidean norm. For definiteness when \(H\ge1\), fix any query \(q\) and
key \(k\in\K\) (weight \(s=e^{q^\top k}>0\)) and compare the two single-token
suffixes \((k,+Mu)\) and \((k,-Mu)\): subtracting their responses gives
\(2Mu\,r_s(D)\), which determines \(D(q)\) uniquely; the empty suffix then
recovers \(N(q)\). Inequality \eqref{eq:budget} holds because testing \(S+X\)
with any suffix of length at most \(H\) is equivalent to testing \(S\) with a
concatenated suffix of length at most \(H+h\).

To see that fixed-\(H\) nonexpansiveness can fail, take unit weights at the
zero key with \(H=1\), \(D=4\), \(\hat D=8\), and constant output \(Mu\).
Before appending, \(s_*=\sqrt{32}>1\), so Theorem~\ref{thm:geometry} gives
\(d_1(S,\hat S)=2M\cdot(4/(5\cdot9))=8M/45\). Appending one token \((0,-Mu)\)
produces \((3Mu,5)\) and \((7Mu,9)\); appending one further token \((0,-Mu)\)
then produces responses \(\tfrac13Mu\) and \(\tfrac35Mu\), whose separation
is \(4M/15>8M/45\).
\end{proof}

For two independently compressed blocks \(S_1,S_2\) with approximations
\(\hat S_1,\hat S_2\), if \(S_2\) and \(\hat S_1\) are realizable by physical
blocks of lengths \(b_2\) and \(\hat b_1\), the triangle inequality through
\(\hat S_1+S_2\) and \eqref{eq:budget} give the compositional bound
\[
d_H(S_1+S_2,\hat S_1+\hat S_2)
 \le d_{H+b_2}(S_1,\hat S_1)+d_{H+\hat b_1}(S_2,\hat S_2).
\]
For abstract or fractionally weighted summaries, applying this bound requires
either a physical realization or a separate certificate that the induced tests
are attainable; the maximum-error merge law of He and Yu for Thompson
distance supplies a sufficient compositional certificate for every
\(H\)~\cite{cast1}.

\begin{proposition}[Public decoding radius]
\label{prop:radius}
Let \(\mathcal F\) be a constant-output family whose pointwise minimum and
maximum masses \(l(q)=\min_{S\in\mathcal F}D(q)\) and
\(U(q)=\max_{S\in\mathcal F}D(q)\) are attained in \(\mathcal F\) at every
\(q\in\Q\). Its uniform \(d_H\)-diameter is
\[
\operatorname{diam}_H(\mathcal F)
 =2M\sup_{q\in\Q}\max_{s\in\A_H(q)}\big[r_s(l(q))-r_s(U(q))\big].
\]
For \(H\ge1\), if \(s_{\max}(q)\le l(q)\) for all \(q\in\Q\) and \(l,U\) are
continuous, then the optimal zero-bit (no-information) decoding radius
\(\inf_{\hat S}\sup_{S\in\mathcal F}d_H(S,\hat S)\) equals exactly
\(\tfrac12\operatorname{diam}_H(\mathcal F)\). An admissible public decoder
attaining this radius uses constant output \(Mu\) and partition mass
\(D_{\rm pub}\) defined pointwise by
\[
r_{s_{\max}}(D_{\rm pub})
 =\tfrac12\big[r_{s_{\max}}(l)+r_{s_{\max}}(U)\big].
\]
\end{proposition}
\begin{proof}
At each \(q\) and \(s\), since \(r_s\) is decreasing and \(l(q),U(q)\) are
attained in \(\mathcal F\), the largest gap occurs between the two endpoints;
commuting the suprema over states and observation tests yields the diameter
formula. By the triangle inequality, every admissible decoder (even one with
varying normalized output) has worst-case error at least half the diameter.
When \(s_{\max}\le l\) and \(l,U\) are continuous, solving for \(D_{\rm pub}\)
yields a continuous positive denominator in \([l,U]\), and
Theorem~\ref{thm:geometry} shows that it achieves
\(\tfrac12\operatorname{diam}_H(\mathcal F)\) pointwise.
\end{proof}

Outside the short-horizon regime \(s_{\max}\le l\), half the diameter remains
a necessary lower bound on the zero-bit radius. The public geometric midpoint
\(D_{\rm pub}=\sqrt{lU}\) always achieves error at most
\(2M\sup_q\tanh(\ln(U(q)/l(q))/8)\) by the relaxed formula. At a single query,
an optimal public decoder constrained to output \(Mu\) can instead balance the
endpoint distances to \(l\) and \(U\) using \eqref{eq:physical}, since the
distance to \(l\) is nondecreasing on \([l,U]\), the distance to \(U\) is
nonincreasing, and both are continuous by compactness of \(\A_H(q)\). The
exact arbitrary-center radius outside the short-horizon regime remains open.

\section{Deterministic Streaming Memory}
\label{sec:deterministic}

We now determine the deterministic retained-bit complexity of constant-output
attention under finite suffix horizons. We begin with an orthogonal cyclic
dictionary and a saturating-counter upper bound (Sec.~\ref{sec:orthogonal}),
establish a general linear mass-inversion reduction (Sec.~\ref{sec:inverse}),
prove matching deterministic lower bounds on orthogonal and low-coherence
probes via Wang's branching-program theorem (Secs.~\ref{sec:lower}--\ref{sec:coherence}),
and give an autonomous positive-accumulator tracker for arbitrary finite probe
grids (Sec.~\ref{sec:positive}).

\subsection{Orthogonal cyclic dictionaries}
\label{sec:orthogonal}

Fix \(d_k\ge m\), key dictionary \(\K=\{0,e_1,\ldots,e_m\}\) (where
\(e_1,\ldots,e_m\) are standard basis vectors), and \(m\) probe queries
\(q_i=\rho e_i\) (\(i=1,\ldots,m\)). A stream consists of \(L\) cyclic rounds
of \(m\) tokens (total length \(T=mL\)): in each round, slot \(i\) carries
either key \(e_i\) or key \(0\), always with historical value \(Mu\). Write
\(w=e^\rho\) for the matched key weight, \(a=w-1\) for the excess weight, and
\(n_i(t)\) for the number of \(e_i\)-tokens observed through prefix \(t\).
Because \(e^{q_i^\top e_i}=w\) while all other keys have weight \(1\) at
probe \(q_i\), the partition mass and maximum suffix mass satisfy
\begin{equation}
D_i(t)=t+a n_i(t),\qquad s_{\max}=Hw.
\label{eq:orthogonal}
\end{equation}
Unless stated otherwise, we assume \(H\ge1\) and \(w\ge2\). On this probe
grid, the terminal masses range over \([T,\,T+aL]\); hence when \(Hw\le T\),
Proposition~\ref{prop:radius} yields the exact normalized zero-bit terminal
threshold
\begin{equation}
\eta\ \ge\ \frac{Hw\,aL}{(T+Hw)(T+aL+Hw)}.
\label{eq:zero}
\end{equation}
When \(H=0\), the constant public output \(Mu\) is exact with zero retained
bits.

Once a probe's partition mass reaches \(D_{\rm cap}=2Hw/\eta\), every
permitted suffix of at most \(H\) tokens carries weight fraction at most
\(\eta/2\) and therefore cannot move the output by more than \(M\eta\).
Consequently, individual population counters can safely saturate once their
contribution passes \(D_{\rm cap}\).

\begin{theorem}[Saturating population counters]
\label{thm:saturation}
For \(H\ge1\), \(w\ge2\), and \(0<\eta\le1\), set \(D_{\rm cap}=2Hw/\eta\) and
\[
C=\min\{L,\lceil D_{\rm cap}/a\rceil\}.
\]
On the orthogonal probe grid, there is a clocked deterministic strong tracker
using \(m\lceil\log(C+1)\rceil\) retained bits. The same retained-bit bound
holds autonomously for terminal accuracy at declared time \(T\). An autonomous
strong tracker uses these counters plus
\(\lceil\log(1+\min\{T,\lceil D_{\rm cap}\rceil\})\rceil\) bits. In
particular, the population fields use \(O(m\log(1+\min\{L,H/\eta\}))\) bits.
\end{theorem}
\begin{proof}
Whenever both \(D\) and \(\hat D\) are at least \(D_{\rm cap}\) at a probe,
every suffix mass \(s\le Hw\) satisfies
\[
2M|r_s(D)-r_s(\hat D)|\le 2M s/D_{\rm cap}\le M\eta.
\]
The algorithm retains \(\hat n_i=\min(n_i,C)\) via a saturating increment for
each arriving key \(e_i\), and decodes \(\hat D_i=t+a\hat n_i\) and
\(\hat N_i=Mu\hat D_i\). If \(\hat n_i<n_i\), then necessarily \(C<L\) and
hence \(aC\ge D_{\rm cap}\), so both \(D_i\) and \(\hat D_i\) exceed
\(D_{\rm cap}\) and the preceding bound applies. For terminal accuracy at a
declared time \(T\), the decoder substitutes \(t=T\) directly. For autonomous
strong tracking, maintain the saturated total count
\(\hat t=\min(t,\lceil D_{\rm cap}\rceil)\) and decode with \(\hat t\) in
place of \(t\): once \(\hat t\) saturates, both \(D_i\) and \(\hat D_i\)
exceed \(D_{\rm cap}\) at every probe. Finally, \(w\ge2\) implies
\(w/a\le2\), yielding the \(O(m\log(1+\min\{L,H/\eta\}))\) bound.
\end{proof}

With a public clock, one can tighten the cap over time using
\[
C_t=\min\{L,\max(0,\lceil(D_{\rm cap}-t)/a\rceil)\}.
\]
Because \(C_t\) is nonincreasing, every slot increment \(b_i\in\{0,1\}\) at
step \(t+1\) satisfies
\[
\min\big(\min(n_i(t),C_t)+b_i,\,C_{t+1}\big)=\min(n_i(t)+b_i,\,C_{t+1}),
\]
so one fixed-width register per population still suffices. At a declared terminal time \(T\), using the
fixed cap \(C_T\) throughout saves space whenever the baseline \(T\) is large.
When \(Hw\le T\), a sharper sufficient terminal condition for clipping at
\(C\) is
\begin{equation}
2\left(\frac{Hw}{T+aC+Hw}-\frac{Hw}{T+aL+Hw}\right)\le\eta,
\label{eq:tightcap}
\end{equation}
since the error vanishes for \(n_i\le C\) and is maximized at \(n_i=L\)
otherwise by Theorem~\ref{thm:geometry}. Using a shared saturated marker for
all \(n_i\in[C,L]\) and decoding it at the midpoint of the two endpoint ratios
halves the left-hand side of \eqref{eq:tightcap}. Note that these saturating
decoders target the finite probe grid; exact counts with \(t\) recover the
full key histogram on any query domain, and we extend sublinear tracking to a
continuous query ball in Sec.~\ref{sec:ball}.

For a fixed cap \(C\), each update performs one saturating increment using
\(O(\log(m+1)+\log(C+1))\) bit operations in addressed registers (plus the
width of \(\hat t\) in the autonomous strong tracker). These are purely
fixed-point count updates, and the attention state can be returned
symbolically via \(t+a\hat n_i\).

\subsection{Recovering populations from physical observations}
\label{sec:inverse}

To prove matching lower bounds, we need a reverse reduction: recovering hidden
population counts from any admissible decoder whose physical error is at most
\(M\eta\). Consider a general dictionary of \(m\) public keys
\(k_1,\ldots,k_m\) plus a zero baseline key, tested at \(p\) probes
\(q_1,\ldots,q_p\). At terminal time \(T\), suppose \(\ell\) active rounds
produce counts \(n\in\{0,\ldots,\ell\}^m\) while all remaining \(T-m\ell\)
slots carry the zero key. Then the probe mass vector is \(D=T\mathbf1+An\),
where \(A\in\R^{p\times m}\) has entries
\[
A_{ij}=e^{q_i^\top k_j}-1.
\]
Independently choosing each count \(n_j\in\{0,\ell\}\) to minimize or maximize
\(A_{ij}n_j\) gives the exact attained coordinate bounds
\begin{align}
l_i &= T+\ell\sum_{j=1}^m\min(0,A_{ij}),\nonumber\\
U_i &= T+\ell\sum_{j=1}^m\max(0,A_{ij}).
\label{eq:box}
\end{align}
Whenever \(T\ge m\ell\), every token contributes weight at least \(e^{-\rho}\),
so \(l_i\ge Te^{-\rho}>0\).

\begin{theorem}[Row-scaled inversion]
\label{thm:inverse}
Assume \(0<l_i\le D_i\le U_i\) for \(i=1,\ldots,p\), choose any nonzero
attainable suffix masses \(s_i\in\A_H(q_i)\setminus\{0\}\), and let
\(A^\dagger\in\R^{m\times p}\) be any left inverse of \(A\) (so
\(A^\dagger A=I\)). From any admissible decoded state \(\hat S\) with
\(d_H(S,\hat S)\le M\eta\), one can recover a population estimate \(\tilde n\)
satisfying
\begin{equation}
\norm{\tilde n-n}_\infty
 \le\eta\,\norm{A^\dagger\operatorname{diag}(\sigma_i)}_{\infty\to\infty},
\qquad
\sigma_i=\frac{(U_i+s_i)^2}{s_i}.
\label{eq:rowbound}
\end{equation}
This holds even if \(\hat S\) has arbitrary admissible normalized outputs.
\end{theorem}
\begin{proof}
At each probe \(i\), evaluate both \(S\) and \(\hat S\) on two length-\(\le H\)
suffixes sharing the key sequence that attains mass \(s_i\): one with all
values \(+Mu\) and one with all values \(-Mu\). Subtracting the two responses
cancels the numerators \(N(q_i)\) and \(\hat N(q_i)\); projecting onto \(u\)
and dividing by \(2M\) yields the exact suffix fraction \(r_{s_i}(D_i)\) for
\(S\) and an estimate \(\hat r_i=r_{s_i}(\hat D_i)\) for \(\hat S\). Because
each decoded response differs from the true response by at most \(M\eta\),
the triangle inequality gives \(|\hat r_i-r_{s_i}(D_i)|\le\eta\). Clipping
\(\hat r_i\) to the known range \([r_{s_i}(U_i),r_{s_i}(l_i)]\) cannot
increase this error. Applying the inverse map \(D=s_i(1/r-1)\)---whose
derivative has magnitude \(s_i/r^2\le(U_i+s_i)^2/s_i=\sigma_i\) on that
interval---produces a mass vector \(\tilde D\) with
\(|\tilde D_i-D_i|\le\eta\sigma_i\) for every \(i\). Setting
\(\tilde n=A^\dagger(\tilde D-T\mathbf1)\) gives
\(\tilde n-n=A^\dagger(\tilde D-D)\) and hence \eqref{eq:rowbound}.
\end{proof}

For a fixed left inverse \(A^\dagger\), the matrix norm in \eqref{eq:rowbound}
is a maximum of nonnegative weighted row sums, so minimizing each sensitivity
\(\sigma_i\) independently is optimal. Because
\(\sigma_i(s)=s+2U_i+U_i^2/s\) decreases on \((0,U_i]\) and increases on
\([U_i,\infty)\), the best attainable mass \(s_i\in\A_H(q_i)\setminus\{0\}\)
is one of the attainable neighbors bracketing \(U_i\).

The same linear inversion accommodates three natural variations: (i) replacing
the zero key by any public baseline key \(k_0\) replaces \(T\mathbf1\) by
\((Te^{q_i^\top k_0})_i\) and subtracts \(e^{q_i^\top k_0}\) from each entry
in row \(i\) of \(A\); (ii) for a rectangular probe matrix \(A\) of full
column rank, any left inverse \(A^\dagger\) works; and (iii) if the active
counts obey a linear constraint \(n=n_0+Pz\), one simply shifts the baseline
by \(An_0\) and uses a left inverse of \(AP\). By contrast, rank deficiency
precludes uniform linear recovery on a box containing a null direction:
discrete injectivity alone does not guarantee stable recovery at a prescribed
error.

\subsection{Matched bounds from active rounds}
\label{sec:lower}

Applying Theorem~\ref{thm:inverse} on the orthogonal cyclic dictionary reduces
deterministic attention tracking to deterministic parallel counting, matching
Theorem~\ref{thm:saturation}.

\begin{theorem}[Deterministic memory at a finite suffix horizon]
\label{thm:matched}
Use the orthogonal cyclic dictionary with \(w\ge2\) and \(0<\eta\le1/128\),
and define the active round count
\begin{equation}
\ell=\min\{L,\lfloor H/(96\eta)\rfloor\}.
\label{eq:ell}
\end{equation}
If \(\ell\ge3m\) and \(T\le w\ell\), the optimal deterministic retained
memory on the probe grid is
\begin{equation}
\Theta\!\left(m\log(1+\min\{L,H/\eta\})\right).
\label{eq:matched}
\end{equation}
This holds both with a free clock (for terminal accuracy or strong tracking)
and autonomously for terminal accuracy at declared time \(T\).
\end{theorem}
\begin{proof}
Restrict to streams that take arbitrary binary inputs during the first
\(\ell\) rounds and pad the remaining \(m(L-\ell)\) slots with public zero
keys. Set \(h=\min(H,\ell)\ge1\). At each probe \(q_i\), using \(h\) copies
of \(e_i\) realizes mass \(s=wh\le w\ell\), while \(T\le w\ell\) and \(a<w\)
give \(U_i=T+a\ell\le2w\ell\) and thus \(U_i+s\le3w\ell\). With \(A=aI\),
\(A^\dagger=a^{-1}I\), and \(a\ge w/2\) (from \(w\ge2\)),
Theorem~\ref{thm:inverse} yields
\[
|\tilde n_i-n_i|\le
\eta\frac{(U_i+s)^2}{a s}\le\frac{18\eta\ell^2}{h}.
\]
By \eqref{eq:ell} and \(\eta\le1/128\), we have \(h\ge96\eta\ell\) whether
\(h=H\) or \(h=\ell\). Hence the recovered count error is at most
\(3\ell/16\), leaving strict slack below \(\ell/3\) (so the recovery map can
be discretized to finite precision on each fixed instance).

Now view any \(B\)-bit deterministic streaming algorithm as a layered
read-once branching program of length \(\ell\) and width at most \(2^B\) over
alphabet \(\{0,1\}^m\): group the \(m\) serial transitions of each active
round into one layer (with public clock indices determined by layer and slot),
and fold the deterministic zero padding and terminal count recovery into the
final-layer output map. The resulting program approximates all \(m\) one-counts
within additive error \(\ell/3\) on every input in \((\{0,1\}^m)^\ell\).
Because \(\ell\ge3m\), Theorem~5.1 of Wang's full version~\cite{wang} gives
\(B=\Omega(m\log\ell)\); for any bounded \(\ell\) below its asymptotic
threshold, the \(2^m\) constant-round vectors \(\{0,\ell\}^m\) differ by
\(\ell>2(3\ell/16)\) and already force \(B\ge m\). Under our hypotheses,
\(\ell\) lies within a constant factor of \(\min\{L,H/\eta\}\), so
Theorem~\ref{thm:saturation} provides the matching upper bounds.
\end{proof}

To illustrate the partial-observation regime, take \(\eta=1/256\), even
\(m\ge4\), \(L=2^m\), and \(H=3m/2\). Then \eqref{eq:ell} gives \(\ell=4m\)
exactly. Choosing \(w\in[2^m,2^{m+1}]\) (score budget \(\rho=\Theta(m)\),
which admits a dyadic value in that interval) ensures \(T=m2^m\le w\ell\), so
the lower bound witnesses \(\Theta(m\log m)\) retained bits using only
\(O(m)\) suffix tokens on a stream of \(m2^m\) historical tokens. By contrast,
exact terminal mass recovery requires
\(\lceil m\log(L+1)\rceil=\Theta(m^2)\) bits, because distinct count vectors
in \(\{0,\ldots,L\}^m\) induce distinct mass vectors.

\subsection{Low-coherence dictionaries}
\label{sec:coherence}

Orthogonal keys require embedding dimension \(d_k\ge m\). We now show that the
same \(\Omega(m\log\ell)\) deterministic lower bound holds in logarithmic key
dimension \(d_k=O(\log(m+1))\) using nearly orthogonal (low-coherence) keys.

Let \(k_i=u_i\) and \(q_i=\rho u_i\) for unit vectors \(u_1,\ldots,u_m\)
satisfying \(|\langle u_i,u_j\rangle|\le\mu\) for all \(i\ne j\), where
\(0\le\mu<1\). Every off-diagonal entry of \(A\) satisfies
\(|A_{ij}|=|e^{\rho\langle u_i,u_j\rangle}-1|\le e^{\mu\rho}\). Whenever
\(e^{(1-\mu)\rho}\ge8m\), we have \(w=e^\rho\ge8m\ge8\), so \(w-1\ge7w/8\)
while the off-diagonal row sum is at most \((m-1)e^{\mu\rho}<w/8\), leaving a
strict diagonal-dominance margin of at least \(3w/4\). Evaluating \(Ax\) at a
coordinate maximizing \(|x_i|\) therefore yields
\(\norm{Ax}_\infty\ge(3w/4)\norm{x}_\infty\), and hence
\(\norm{A^{-1}}_{\infty\to\infty}\le4/(3w)\)---the classical Varah bound for
strict row diagonal dominance~\cite{varah}.

The exact mass bounds are still given by \eqref{eq:box} (note that negative
cross scores can make \(l_i<T\), though \(l_i\ge Te^{-\mu\rho}>0\)). When
\(T\le w\ell\), the upper endpoint satisfies
\(U_i\le w\ell+(w-1)\ell+\frac{w}{8}\ell\le\frac{17}{8}w\ell\). Taking
\(s_i=wh\le w\ell\) with \(h=\min(H,\ell)\) as in Theorem~\ref{thm:matched}
gives \(U_i+s_i\le\frac{25}{8}w\ell\), so Theorem~\ref{thm:inverse} bounds
the count error by
\(\eta\cdot\frac{4}{3w}\cdot\frac{(25/8)^2w^2\ell^2}{wh}
 =\frac{625}{48}\frac{\eta\ell^2}{h}\le\frac{16\eta\ell^2}{h}\le\frac{\ell}{6}\).
The \(\Omega(m\log\ell)\) lower bound therefore survives in the low-coherence
family. A public sign code achieves \(d_k=O(\mu^{-2}\log(m+1))\): by
Hoeffding's inequality, normalized independent Rademacher vectors have
\(|\langle u_i,u_j\rangle|>\mu\) with probability at most
\(2e^{-d_k\mu^2/2}\) per pair, so a union bound guarantees a good code, and
taking \(d_k\) to be a power of four makes every normalized coordinate dyadic.
For constant \(\mu\), we obtain \(d_k=O(\log(m+1))\) and
\(\rho=O(\log(m+1))\) whenever the score budget also satisfies \(T\le w\ell\).

If nonnegative off-diagonal scores are desired (preserving \(l_i\ge T\)),
replacing each \(u_i\) by \((u_i,1)/\sqrt2\) with \(q_i=\rho(u_i,1)/\sqrt2\)
yields cross scores \(\rho(1+\langle u_i,u_j\rangle)/2\ge0\) and diagonal
score \(\rho\), using coherence \((1+\mu)/2\). More generally, nearly constant
off-diagonal terms can be removed via a public nonzero baseline key \(k_0\),
so that only the off-diagonal \emph{differences} \(A_{ij}\) must be small; the
row-scaled criterion \eqref{eq:rowbound} automatically incorporates both the
certified upper mass and the background mass of each geometry.

\subsection{Positive saturating accumulators}
\label{sec:positive}

For non-orthogonal dictionaries such as the low-coherence family above,
population counts no longer decouple across probes. Nevertheless, an
autonomous deterministic tracker can maintain each probe's partition mass
directly using a downward-rounded, saturating nonnegative integer register---with
neither a clock nor a known horizon \(T\).

\begin{theorem}[Finite-grid partition accumulators]
\label{thm:positive}
For constant-output histories on \(p\) public probes \(q_1,\ldots,q_p\), let
\(b_i=\min_{k\in\K}e^{q_i^\top k}\) and \(w_i=\max_{k\in\K}e^{q_i^\top k}\).
For \(0<\eta\le1\) and \(H\ge1\), there is an autonomous deterministic strong
tracker using
\begin{equation}
\sum_{i=1}^p
 \left\lceil\log\!\left(1+
   \left\lceil\frac{4Hw_i}{\eta\Delta_i}\right\rceil\right)\right\rceil
\label{eq:latticebits}
\end{equation}
retained bits, where each public dyadic lattice spacing satisfies
\(\eta b_i/16<\Delta_i\le\eta b_i/8\). In particular, this is
\(O(p[\log(1+H/\eta^2)+\rho])\) bits, and the same registers work at every
prefix for an unknown horizon \(T\).
\end{theorem}
\begin{proof}
At probe \(i\), for each arriving key choose a certified lower approximation
to its weight \(e^{q_i^\top k}\) within \(\Delta_i\), and round down to the
lattice \(\Delta_i\mathbb Z\). The total rounding loss per token is at most
\(2\Delta_i\le\eta b_i/4\le(\eta/4)e^{q_i^\top k}\), so each rounded weight is
strictly positive and at least \((1-\eta/4)\) times the true weight. Accumulate
its integer lattice coefficient in a register capped at
\(Q_i=\lceil4Hw_i/(\eta\Delta_i)\rceil\); because saturation commutes with
addition of nonnegative integers, the register stores
\(\min(D_i'/\Delta_i,Q_i)\), where \(D_i'\) is the uncapped rounded mass sum.
The decoder outputs \(\hat D_i=\Delta_i\) times the register and
\(\hat N_i=Mu\hat D_i\), which is strictly positive after the first token.

The rounding contribution to the physical distance in \eqref{eq:physical}
is at most \(2M(D_i-D_i')/D_i\le M\eta/2\), using
\(s/(D_i'+s)\le1\) and \(D_i+s\ge D_i\).
If saturation activates (\(\hat D_i<D_i'\)), then both \(D_i'\) and
\(\hat D_i\) are at least \(4Hw_i/\eta\), incurring at most another \(M\eta/2\)
by \eqref{eq:physical}. The triangle inequality yields total error at most
\(M\eta\). Finally, \(w_i/b_i\le e^{2\rho}\) implies
\(4Hw_i/(\eta\Delta_i)\le 64He^{2\rho}/\eta^2\), giving the asymptotic bit
bound.
\end{proof}

On a finite key alphabet, the integer increments (pre-clipped at \(Q_i\)) can
be stored in a read-only public table, so each update performs bit operations
proportional to the sum of the touched field widths (plus addressing) using
only one probe register and an index in scratch. With on-demand kernel
evaluation, the required accuracy \(\Delta_i\) is explicit while the
evaluator's precision, scratch, and time are separate. A symbolic decoder can
read one register at a time, and update arithmetic involves no signs or
cancellations; however, Theorem~\ref{thm:positive} applies only to a fixed
finite probe grid rather than a continuous query domain.

Combining the low-coherence lower bound of Sec.~\ref{sec:coherence} with
exact counts and Theorem~\ref{thm:positive} yields the following corollary.

\begin{corollary}[Deterministic memory on low-coherence probes]
\label{cor:coherence}
Use the signed low-coherence cyclic family of Sec.~\ref{sec:coherence} on
\(m\) public probes, with \(H\ge1\), \(0<\eta\le1/128\), and \(\ell\) as in
\eqref{eq:ell}. If \(\ell\ge3m\), \(T\le w\ell\), and
\(e^{(1-\mu)\rho}\ge8m\), deterministic retained memory is
\(\Omega(m\log(1+\ell))\) and at most
\[
O\!\left(m\min\{\log(L+1),\,\log(1+H/\eta^2)+\rho\}\right).
\]
These bounds hold for terminal accuracy at a declared time or strong tracking
with a free clock, and they match whenever \(\rho=O(\log(1+\ell))\). For
fixed \(0<\mu<1\), the public dictionary can be realized in dimension
\(d_k=O(\log(m+1))\).
\end{corollary}
\begin{proof}
Sec.~\ref{sec:coherence} gives count recovery error at most \(\ell/6<\ell/3\),
so the layered branching-program reduction of Theorem~\ref{thm:matched} yields
\(\Omega(m\log(1+\ell))\). The upper bound is the smaller of storing exact
counts (using the clock or declared time \(T\)) and applying
Theorem~\ref{thm:positive}. When \(\ell=L\), exact counts match the lower
bound; when \(\ell<L\), \(\ell=\Theta(H/\eta)\) and
\(\log(1+H/\eta^2)\le2\log(1+H/\eta)\) for \(H\ge1\), so the bounds match
whenever \(\rho=O(\log(1+\ell))\). The Rademacher sign code of
Sec.~\ref{sec:coherence} supplies the dimension bound.
\end{proof}

\section{Clock-Assisted Randomized Strong Tracking}
\label{sec:randomized}

Deterministic tracking paid \(\Omega(m\log\Lambda)\) bits because even exact
or saturating counters must track counts up to order \(\Lambda\). With
randomization and a free clock, we need only maintain additive count error
proportional to elapsed time \(t\). In this section we show that additive
population error \(O(\eta t/m)\) suffices for the relaxed metric
(Sec.~\ref{sec:additive-acc}), construct a geometric-epoch subsampling
estimator whose retained memory grows only triple-logarithmically in the
horizon (Sec.~\ref{sec:epoch-est}), and couple it with a public finite-horizon
cutoff so sampling stops once the prefix outweighs all permitted suffixes
(Sec.~\ref{sec:random-sat}).

\subsection{Additive population accuracy}
\label{sec:additive-acc}

On the orthogonal probe grid, suppose the excess weight satisfies
\(a=w-1\le cm\) for a public constant \(c\ge1\). At any nonempty prefix
\(t\ge1\), if every population estimate satisfies
\(|\hat n_i(t)-n_i(t)|\le\eta t/(2cm)\), then
\(|\hat D_i(t)-D_i(t)|=a|\hat n_i(t)-n_i(t)|\le\eta t/2\le\eta D_i(t)/2\),
since \(D_i(t)=t+an_i(t)\ge t\). For any positive masses \(D,\hat D>0\) and
constant output \(Mu\), bounding \(s/(\hat D+s)\le1\) in \eqref{eq:physical}
gives the constant-output relaxed inequality
\begin{equation}
2M|r_s(D)-r_s(\hat D)|\le 2M\frac{|D-\hat D|}{D}
\qquad\text{for all }s\ge0.
\label{eq:relaxed-rel}
\end{equation}
Hence an additive population error of at most \(\eta t/(2cm)\) guarantees
\(d_{\rm app}(S_t,\hat S_t)\le M\eta\) even under the relaxed metric. Partial
rounds require no special treatment: the clock supplies \(t\) directly even
when a population has received fewer than \(\lceil t/m\rceil\) slots, and
during the first round (\(1\le t\le m\)) we can store every increment exactly
using one bit per population.

More generally, for a probe matrix \(A\) with \(D(t)=t\mathbf1+An(t)\) and a
public lower-floor constant \(b>0\) guaranteeing \(D_i(t)\ge bt\), any count
estimate with \(\norm{\hat n-n}_\infty\le\beta_0 t/m\) yields relative mass
error at most \(\beta_0\norm A_{\infty\to\infty}/(bm)\) after flooring each
decoded denominator at \(bt\). For the signed low-coherence code, every token
has weight at least \(e^{-\mu\rho}\), so one may take \(b=e^{-\mu\rho}\).
Thus the orthogonal scaling extends whenever \(\norm A_{\infty\to\infty}/(bm)\)
is bounded; a larger diagonal or smaller background floor simply requires a
finer population tolerance.

\subsection{Geometric-epoch population estimator}
\label{sec:epoch-est}

The core randomized building block is a clocked, all-prefix population
estimator over a cyclic binary stream. By doubling epoch lengths and halving
the sampling probability across epochs, the expected number of sampled events
per epoch stays bounded by a constant times \(\beta^{-2}\ln(mJ_U/\delta)\),
independent of epoch length.

\begin{lemma}[Clocked population estimates]
\label{lem:population}
In a cyclic stream of \(m\) binary slots per round, let \(n_i(t)\) count the
positive increments in slot \(i\) through token \(t\). Let \(U\ge1\) be a
public token horizon and set \(P_U=\lfloor(U-1)/m\rfloor\). The number of
nonempty dyadic epochs after the first round is \(0\) if \(P_U=0\) and
\(1+\lfloor\log P_U\rfloor\) otherwise; let \(J_U\) be the maximum of this
count and \(1\). Given a free exact clock, a dyadic grid step
\(\beta=2^{-j}\le1/4\), and \(0<\delta<1/2\), there is a randomized tracker
producing nonnegative dyadic estimates \(\hat n(t)\) such that
\begin{equation}
\Pr\!\left[\forall\,1\le t\le U,\
 \norm{\hat n(t)-n(t)}_\infty\le3\beta t/m\right]\ge1-\delta .
\label{eq:population-event}
\end{equation}
The estimates are exact throughout the first round (including partial rounds),
the guarantee holds for predictable adaptive inputs, and the worst-case
retained bit complexity is
\begin{equation}
O\!\left(m[\log(1/\beta)+\log\log(2mJ_U/\delta)]\right).
\label{eq:populationbits}
\end{equation}
\end{lemma}

\begin{proof}
\emph{Algorithm.}
During the first round (\(1\le t\le\min(m,U)\)), store each population's bit
exactly; if \(U\le m\) (\(P_U=0\)), this already completes the stream.
Otherwise, discretize normalized counts onto the dyadic grid
\(\beta\mathbb Z\cap[0,1]\) and initialize \(\theta_i(1)=n_i(m)\) at the end
of round \(1\). For each power of two \(R\ge1\), the \(R\)-th dyadic epoch
processes tokens \(mR+1\) through \(\min(2mR,U)\) (it is nonempty exactly when
\(R\le P_U\), yielding the stated epoch count). Throughout epoch \(R\), we
retain the normalized pre-epoch estimate \(\theta_i(R)\approx n_i(mR)/R\) and
subsample each positive increment in slot \(i\) independently with fresh
probability
\begin{equation}
K=\left\lceil 4\beta^{-2}\ln(2mJ_U/\delta)\right\rceil,\qquad
p_R=\min\{1,\,2^{\lceil\log K\rceil}/R\}.
\label{eq:rate}
\end{equation}
We store the sampled count \(Y_i\) in a register capped at
\(\min\{R,\lceil2p_R R\rceil\}\). At any interior prefix of epoch \(R\), the
decoder returns the nonnegative dyadic estimate \(R\theta_i(R)+Y_i/p_R\).
At the completion of a full epoch (\(t=2mR\)), we update
\begin{equation}
\theta_i(2R)=\round_{\beta}\!
  \left(\clip_{[0,1]}
    \left(\frac{\theta_i(R)+Y_i/(p_R R)}{2}\right)\right),
\label{eq:epoch-update}
\end{equation}
reset \(Y_i\) to zero, and decode using \(2R\theta_i(2R)\). Because the public
clock \(t\) alone determines the active epoch and slot index, no epoch counter
is stored.

\emph{Within-epoch concentration.}
Fix an epoch \(R\) and population \(i\), and condition on all history prior to
epoch \(R\). Let \(b_j\in\{0,1\}\) indicate a positive increment at the
\(j\)-th slot of population \(i\) in this epoch; under a predictable adaptive
policy, \(b_j\) is determined before its fresh sampling coin
\(I_j\sim\operatorname{Bernoulli}(p_R)\). For the uncapped sample count, the
deviation from \(p_R\) times the true epoch count is the sum of
\(X_j=b_j(I_j-p_R)\), which form martingale differences with \(|X_j|\le1\) and
conditional second moments at most \(p_R\). If \(p_R=1\), the error is zero.
Otherwise, for \(0\le\lambda\le1\), expanding the exponential shows
\(\mathbb E[\exp(\pm\lambda X_j)\mid\text{past}]\le\exp(\lambda^2p_R)\):
the linear term vanishes, and since \(|X_j|\le1\), \(0\le\lambda\le1\), and
\(\sum_{k\ge2}1/k!=e-2<1\), higher-order terms sum in modulus to at most
\(\lambda^2\mathbb E[X_j^2\mid\text{past}]\). Hence
\(\exp(\pm\lambda\sum_{j\le k}X_j-k\lambda^2p_R)\) is a nonnegative
supermartingale with initial value \(1\). Stopping at the first crossing of
\(\pm\sum_{j\le k}X_j\) above \(\beta p_R R\) (or at the end of the epoch) and
setting \(\lambda=\beta/2\le1/8\) gives the two-sided maximal bound
\begin{equation}
\Pr\!\left[\max_{k\le R}\left|\sum_{j=1}^k X_j\right|
 >\beta p_R R\right]\le
 2\exp(-\beta^2p_R R/4),
\label{eq:epoch-tail}
\end{equation}
which holds equally for a truncated final epoch. This is a bounded-increment
maximal inequality of the type in~\cite{freedman,howard}; no independence
between epochs is required.

\emph{Union bound and cap inactivity.}
Whenever \(p_R<1\), \eqref{eq:rate} gives \(p_R R\ge K\), so the right side of
\eqref{eq:epoch-tail} is at most \(\delta/(mJ_U)\). Taking a union bound over
all at most \(mJ_U\) population--epoch pairs produces a single event of
probability at least \(1-\delta\). On this event, every uncapped sample count
stays at most \(\min\{R,(1+\beta)p_R R\}\), so the register cap never fires
(as \(\beta\le1/4<1\)). Thus \(Y_i/p_R\) tracks the true epoch increments
within \(\beta R\) at every slot---and hence also at intermediate tokens between
slots, where \(n_i\) is unchanged.

\emph{Boundary error recurrence.}
Write \(e(R)=\max_i|\theta_i(R)-n_i(mR)/R|\) for the maximum boundary
frequency error. Since the true ratio \(n_i(2mR)/(2R)\) lies in \([0,1]\),
clipping in \eqref{eq:epoch-update} cannot increase error, while dyadic
rounding adds at most \(\beta/2\). Combining this with the within-epoch error
\(\beta R\) gives
\[
e(2R)\le \frac{e(R)}{2}+\frac{\beta}{2}+\frac{\beta}{2}
     =\frac{e(R)}{2}+\beta .
\]
Because \(e(1)=0\), induction yields \(e(R)\le2\beta\) at every epoch boundary
\(R\). Inside epoch \(R\), the decoded count error is therefore at most
\(2\beta R+\beta R=3\beta R\le3\beta t/m\) at every prefix \(t>mR\); at an
exact boundary \(t=2mR\), the restarted estimate has error at most
\(2\beta(2R)=2\beta t/m\).

\emph{Retained space.}
Each normalized field \(\theta_i\) uses \(\lceil\log(1+1/\beta)\rceil\) bits.
If \(p_R=1\), the sample cap is \(R\le2^{\lceil\log K\rceil}\le2K\); if
\(p_R<1\), then \(p_R R=2^{\lceil\log K\rceil}\le2K\). In both cases \(Y_i\)
lies in \(\{0,\ldots,4K\}\) and uses \(\lceil\log(4K+1)\rceil\) bits. Both
fields update in place, yielding \eqref{eq:populationbits}.
\end{proof}

Applying Lemma~\ref{lem:population} over the full stream immediately yields a
triple-logarithmic tracker under the relaxed distance \(d_{\rm app}\).

\begin{theorem}[Clocked epoch tracking]
\label{thm:epoch}
On the orthogonal cyclic family with \(a\le cm\), \(c\ge1\), \(0<\eta\le1\),
and \(0<\delta<1/2\), there is a clocked randomized algorithm guaranteeing
\[
\Pr\!\left[\max_{1\le t\le T}d_{\rm app}(S_t,\hat S_t)\le M\eta\right]
 \ge1-\delta
\]
for every predictable adaptive policy in Sec.~\ref{sec:model}. With
\(J_L=1+\lfloor\log L\rfloor\), its worst-case retained space over all coin
outcomes is
\begin{equation}
O\!\left(m[\log(2c/\eta)+\log\log(2mJ_L/\delta)]\right).
\label{eq:epochbits}
\end{equation}
At fixed \(m,\eta,\delta,c\), the horizon dependence is
\(O(m[1+\log\log\log(T+8)])\).
\end{theorem}

\begin{proof}
Invoke Lemma~\ref{lem:population} with horizon \(U=T\) and dyadic step
\(\beta\in(\eta/(12c),\eta/(6c)]\) (so \(\beta\le1/6<1/4\)). Since
\(P_T=L-1\), the epoch count satisfies \(J_T\le J_L\). On the joint event
\eqref{eq:population-event}, decode \(\hat D_i(t)=t+a\hat n_i(t)\) and
\(\hat N_i(t)=Mu\hat D_i(t)\). The population error is at most
\(3\beta t/m\le\eta t/(2cm)\), so the relaxed relative-mass bound
\eqref{eq:relaxed-rel} holds at every prefix \(1\le t\le T\). Substituting
\(\beta=\Theta(\eta/c)\) into \eqref{eq:populationbits} yields
\eqref{eq:epochbits}.
\end{proof}

\parhead{Update workspace and autonomous alternatives.}
Because the clock word determines both the round and the power-of-two epoch
\(R=2^j\), no epoch index is retained. Sampling
\(\operatorname{Bernoulli}(p_R)\) uses at most \(j\) fresh fair bits (testing
whether an all-zeros prefix occurs, terminating early at the first one). Since
\(p_R R\) in \eqref{eq:epoch-update} is a power of two, boundary updates use
only integer additions, bit shifts, and fixed-grid rounding. Using ordinary
binary division to extract round and slot indices from \(t\) takes \(O(s_0)\)
live scratch bits and \(O(s_0^2)\) bit operations per interior slot, plus
\(O(ms_0^2)\) at a full epoch boundary, where
\[
s_0=\lceil\log(2T+2)\rceil+\lceil\log(2K)\rceil+
     \lceil\log(1/\beta)\rceil+\lceil\log(m+1)\rceil .
\]
Scratch space is reused across populations; estimates decode as exact dyadic
rationals, returning the attention state symbolically with \(w\) (numerical
evaluation adds kernel and output-precision workspace).

Without an external clock, simulating the clock costs \(\lceil\log(T+1)\rceil\)
retained bits. Alternatively, for a declared horizon \(T\), tracking all
\(m+1\) key populations (including the zero key) with Nelson--Yu relative
counters~\cite{nelsonyu} capped at count \(2T\), relative error \(\eta/2\),
and failure budget \(\delta/((m+1)T)\) per counter and local count gives an
autonomous \(O(m\log\log(T+2))\)-bit bound at fixed \(\eta,\delta\): the cap
never triggers on the joint success event, and the positive weighted sum
inherits relative accuracy \(\eta/2\) at every query.

\subsection{Saturation at a finite physical horizon}
\label{sec:random-sat}

Theorem~\ref{thm:epoch} tracks the relaxed metric through all \(T\) tokens, so
its memory grows with \(L\) even when the physical suffix budget \(H\) is
small. Under \(d_H\), we can stop sampling as soon as the public prefix
baseline \(t\) outweighs every \(H\)-token suffix.

\begin{theorem}[Finite-horizon clocked upper bound]
\label{thm:randomcap}
On the orthogonal cyclic family with \(a\le cm\), \(c\ge1\), \(0<\eta\le1\),
and \(0<\delta<1/2\), zero retained bits suffice if \(H=0\). Otherwise, set
\[
T_{\rm eff}=\min\{T,\lceil 2Hw/\eta\rceil\},\qquad
P=\left\lfloor (T_{\rm eff}-1)/m\right\rfloor .
\]
Let \(E_{\rm eff}=0\) if \(P=0\) and \(E_{\rm eff}=1+\lfloor\log P\rfloor\)
otherwise, and set \(J_{\rm eff}=\max(1,E_{\rm eff})\). Then joint physical
strong tracking with probability at least \(1-\delta\) uses
\begin{equation}
O\!\left(m[\log(2c/\eta)+\log\log(2mJ_{\rm eff}/\delta)]\right)
\label{eq:randomcap}
\end{equation}
worst-case retained bits, including for predictable adaptive inputs.
\end{theorem}
\begin{proof}
When \(H=0\), the public output \(Mu\) is exact throughout. For \(H\ge1\),
since \(D_i(t)\ge t\) and every suffix has mass at most \(Hw\),
Theorem~\ref{thm:geometry} implies that the zero-bit public pair \((Mut,t)\)
incurs physical error at most \(2MHw/t\) at every probe---which is at most
\(M\eta\) pathwise whenever \(t\ge 2Hw/\eta\). We therefore apply
Lemma~\ref{lem:population} with horizon \(U=T_{\rm eff}\) (so
\(J_U=J_{\rm eff}\), even if the final epoch is incomplete) and decode as in
Theorem~\ref{thm:epoch} through \(t=T_{\rm eff}\). Once the public clock
reaches the cutoff, the algorithm discards all registers and switches
permanently to \((Mut,t)\), requiring no random event on later prefixes.
\end{proof}

\section{Randomized Lower Bounds}
\label{sec:random-lower}

We prove the matching triple-logarithmic randomized lower bound in three
steps. First, Lemma~\ref{lem:floor} converts Wang's deterministic
parallel-counting width bound into a tiny uniform failure floor \(2^{-mn}\)
that holds conditionally from any fixed starting configuration. Second,
Lemma~\ref{lem:embedding} embeds a short \(n\)-round counting instance inside
a single geometric epoch \((R,2R]\) so that accurate physical decoding at
\(t=2mR\) recovers all \(m\) counts. Third, Theorem~\ref{thm:repeated} places
independent instances across all eligible dyadic epochs and multiplies their
conditional survival probabilities to force joint failure above \(\delta\).
Finally, Lemma~\ref{lem:packing} covers bounded short horizons via binary
packing.

\begin{lemma}[Conditional failure floor]
\label{lem:floor}
There are universal constants \(c_0>0\) and integer \(n_0\ge1\) with the
following property. Consider \(n\ge\max(3m,n_0)\) layers over alphabet
\(\{0,1\}^m\) with independent uniform inputs, and a randomized machine with
at most \(2^B\) retained configurations at each layer. If \(B<c_0m\log n\),
then the probability of an additive count error strictly exceeding \(n/3\) in
at least one coordinate is at least \(2^{-mn}\). This bound holds from every
fixed initial configuration, with any fixed public clock offset, and with any
fixed side information supplied to the terminal count decoder.
\end{lemma}
\begin{proof}
By the deterministic parallel-counting width bound of Wang~\cite[full version,
Thms.~1.7 and~5.1]{wang}, every deterministic layered read-once branching
program of length \(n\ge\max(3m,n_0)\) and width at most \(2^B<n^{c_0m}\)
(with layer-dependent transitions) fails to approximate all \(m\) one-counts
within \(n/3\) on at least one of the \(2^{mn}\) inputs.

To transfer this bound to a randomized machine, freeze its randomness into a
random deterministic program as follows. Each tuple of (layer, retained state,
input symbol) defines a transition distribution over next states after
integrating out temporary scratch and all fresh update coins (even if their
number varies with state or input). Independently draw one next state from
each transition distribution and one endpoint output per terminal state from
its decoding distribution before the input is read. Because the initial
configuration is fixed and each transition tuple includes its layer index,
every fixed input visits each tuple at most once, using a tuple determined
solely by earlier layers' draws. By induction over layers, the frozen program
has the exact same per-input state and output distribution as the original
randomized machine. Any fixed clock offset or side information merely labels
these maps, while any persistent seed or tape pointer is part of the retained
state, so every frozen realization has width at most \(2^B\). Each realization
therefore fails with probability at least \(2^{-mn}\) over a uniform input,
and averaging over the frozen maps proves the lemma.
\end{proof}

\begin{lemma}[Physical embedding of a short counting instance]
\label{lem:embedding}
Consider the orthogonal cyclic dictionary with either \(w=m+1\) or a public
dyadic score \(\rho\in[\ln(m+1),\ln(m+1)+1/4]\) and \(w=e^\rho\). Suppose
\(0<\eta\le1/256\), \(R\ge2n\), and \(H\ge R\). From any fixed prefix of
\(R\) complete rounds, the next \(R\) rounds can encode an arbitrary \(n\)-step
parallel counting instance in \((\{0,1\}^m)^n\) such that accurate physical
decoding at \(t=2mR\) recovers all \(m\) counts to additive error at most
\(50\eta n<n/3\), using only the decoded state at \(t=2mR\) and the fixed
pre-epoch counts \(n_i(mR)\) as side information.
\end{lemma}
\begin{proof}
Repeat each of the \(n\) binary input vectors \(r=\lfloor R/n\rfloor\) times
and fill the remaining \(R-rn\) rounds of the epoch with public zero keys.
Writing \(c_i\) for the one-count of coordinate \(i\) in the short instance,
we have \(n_i(2mR)=n_i(mR)+rc_i\). At \(t=2mR\), every probe mass lies in
\([2mR,\,2(m+a)R]\). Because \(H\ge R\), at each probe \(q_i\) the two
suffixes of \(R\) copies of \(e_i\) with values \(+Mu\) and \(-Mu\) are
permitted physical suffixes of mass \(s_i=wR\). Applying
Theorem~\ref{thm:inverse} (with \(A=aI\), \(A^\dagger=a^{-1}I\), and
\(U_i=2(m+a)R\)) bounds each recovered endpoint count error by
\begin{equation}
|\tilde n_i(2mR)-n_i(2mR)|
 \le \eta R\,\frac{(2m+2a+w)^2}{aw}\ \le\ 25\eta R.
\label{eq:hardconstant}
\end{equation}
Indeed, \(w\ge m+1\) gives \(a=w-1\ge m\), so \(2m+2a+w\le4a+w\) and
\(x=w/a\in(1,2]\); the resulting ratio \((4+x)^2/x\) decreases on \([1,2]\)
and equals \(25\) at \(x=1\). Subtracting the known pre-epoch count
\(n_i(mR)\) in the recovery map and dividing by \(r\) yields count error at
most \(25\eta R/r\le50\eta n\) (since \(R\ge2n\) ensures \(rn\ge R/2\)),
which is strictly below \(n/3\) for \(\eta\le1/256\). Note that only the
terminal recovery map uses \(n_i(mR)\), the dyadic interval of width \(1/4\)
always contains a multiple of \(1/4\) with \(a=O(m)\), and the strict slack
below \(n/3\) allows finite-precision numerical recovery on any fixed
instance.
\end{proof}

\begin{theorem}[Repeated-epoch lower bound]
\label{thm:repeated}
Use the dictionary of Lemma~\ref{lem:embedding} with \(0<\eta\le1/256\),
\(0<\delta<1\), and a free clock, and let \(c_0,n_0\) be the universal
constants from Lemma~\ref{lem:floor}. Set \(K_H=\min\{\lfloor L/2\rfloor,H\}\).
When \(K_H\ge1\), define the number of dyadic scales and eligible epochs
\[
J=1+\lfloor\log K_H\rfloor,\qquad
J'(n)=\max\{0,J-\lceil\log(2n)\rceil\},
\]
and set \(J=J'(n)=0\) when \(K_H=0\). For every integer
\(n\ge\max(3m,n_0)\) satisfying
\begin{equation}
(1-2^{-mn})^{J'(n)}<1-\delta ,
\label{eq:exactcriterion}
\end{equation}
strong tracking requires at least \(c_0m\log n\) worst-case retained bits,
even on oblivious inputs.
\end{theorem}
\begin{proof}
The eligible epochs correspond to powers of two \(R\in[2n,K_H]\), giving
exactly \(J'(n)\) disjoint blocks of rounds \((R,2R]\) inside the \(L\)-round
stream (each satisfying \(H\ge R\) and \(2R\le L\)). Before the stream begins,
draw an independent uniform short instance in \((\{0,1\}^m)^n\) for each
eligible epoch, embed it over rounds \(R+1,\ldots,2R\) via
Lemma~\ref{lem:embedding}, and pad all remaining slots with public zero keys.

Suppose an algorithm uses \(B<c_0m\log n\) retained bits. At the start of any
eligible epoch \(R\), condition on the entire prefix through token \(mR\), all
past update coins and retained states, and all past endpoint decoding outcomes.
Because the short inputs are independent and decoding is read-only, the next
epoch's short input remains uniform and independent of this conditioning,
while the algorithm's starting state and pre-epoch counts \(n_i(mR)\) are
fixed. Grouping the \(mr\) serial updates for each repeated input vector into
one layer produces a length-\(n\), width-\(2^B\) randomized branching program
(with public clock indices fixed by layer and slot), and folding the epoch's
trailing zero padding plus Lemma~\ref{lem:embedding}'s count recovery (with
fixed side information \(n_i(mR)\)) into the terminal decoder yields a
machine meeting Lemma~\ref{lem:floor}. Thus, conditional on the past, count
recovery fails with probability at least \(p=2^{-mn}\); by
Lemma~\ref{lem:embedding}, count failure implies physical decoding failure at
endpoint \(t=2mR\).

Let \(A_j\) be the event that the algorithm succeeds at all of the first \(j\)
eligible epoch endpoints. Because \(A_{j-1}\) is determined by the past before
the \(j\)-th eligible epoch begins, conditioning gives
\(\Pr(A_j)\le(1-p)\Pr(A_{j-1})\), and induction yields
\(\Pr(A_{J'(n)})\le(1-p)^{J'(n)}\). Since the all-prefix strong-tracking event
is contained in \(A_{J'(n)}\), criterion \eqref{eq:exactcriterion} makes its
average probability over random streams strictly less than \(1-\delta\).
Hence at least one fixed stream in the family fails with probability strictly
greater than \(\delta\).
\end{proof}

Since \((1-2^{-mn})^{J'(n)}\le\exp(-J'(n)2^{-mn})\), the simpler condition
\(J'(n)2^{-mn}>c_\delta:=-\ln(1-\delta)\) implies \eqref{eq:exactcriterion}.
For \(J\ge1\), an explicit choice is
\begin{equation}
n=\left\lfloor \frac{\log(J/(4c_\delta))}{m}\right\rfloor,
\label{eq:explicitn}
\end{equation}
provided \(n\ge\max(3m,n_0)\) and \(\lceil\log(2n)\rceil\le J/2\), which
immediately ensures \(J'(n)\ge J/2\) and \(J'(n)2^{-mn}\ge2c_\delta\).
Choosing the largest admissible \(n\) directly in \eqref{eq:exactcriterion}
avoids these sufficient restrictions. At fixed \(m,\delta\) and growing
\(K_H\), \eqref{eq:explicitn} yields \(n=\Theta(\log J)\) with only
\(O(\log\log J)\) excluded early scales, giving
\(c_0m\log n=\Omega(m\log\log\log K_H)\); for growing \(m\), it additionally
requires \(\log(J/(4c_\delta))\ge m\max(3m,n_0)\). Crucially, this
multiplication of survival probabilities relies on \emph{joint} all-prefix
tracking: at a single endpoint the failure floor \(2^{-mn}\) can lie far below
\(\delta\), so the argument has no counterpart for a marginal per-time
guarantee.

To cover short or bounded horizons (including \(L=1\) and terminal accuracy at
\(H\ge L\)), we pair Theorem~\ref{thm:repeated} with a direct binary packing
bound.

\begin{lemma}[Binary packing at an observable prefix]
\label{lem:packing}
On the dictionary of Lemma~\ref{lem:embedding} with \(H\ge1\) and
\(0<\eta\le1/256\), strong tracking requires \(B\ge m+\log(1-\delta)\)
retained bits. If \(H\ge L\), the same lower bound holds for terminal
accuracy.
\end{lemma}
\begin{proof}
For strong tracking, let round \(1\) carry an arbitrary binary vector
\(x\in\{0,1\}^m\). If \(x,x'\in\{0,1\}^m\) differ at coordinate \(i\),
appending a single token \((e_i,-Mu)\) at probe \(q_i\) witnesses a physical
gap of \(2Mwa/((m+w)(m+a+w))>M/6\), since \(w\ge m+1\) and \(a\ge w/2\).
For terminal accuracy when \(H\ge L\), repeat \(x\) across all \(L\) rounds
and test with \(L\) copies of \((e_i,-Mu)\); all masses scale by \(L\),
preserving the same gap \(>M/6\). Because \(2M\eta\le M/128<M/6\), the
\(2^m\) accuracy balls \(G_x=\{\hat S:d_H(S(x),\hat S)\le M\eta\}\) are
pairwise disjoint by the triangle inequality.

For any fixed retained configuration \(z\) (among at most \(2^B\) states),
disjointness implies \(\sum_{x}\Pr[\hat S(z)\in G_x]\le1\), even with fresh
decoder coins. Bounding each transition probability \(\Pr[Z=z\mid x]\le1\)
and averaging over uniform \(x\in\{0,1\}^m\) gives
\[
1-\delta\le\frac{1}{2^m}\sum_{x}\sum_{z}\Pr[Z=z\mid x]\Pr[\hat S(z)\in G_x]
 \le 2^{B-m},
\]
so \(B\ge m+\log(1-\delta)\).
\end{proof}

\section{Deterministic and Randomized Complexity on a Common Dictionary}
\label{sec:separation}

Combining the deterministic and randomized bounds of
Secs.~\ref{sec:deterministic}--\ref{sec:random-lower} on the moderate-score
orthogonal dictionary (\(w=m+1\)) yields a tight separation between
logarithmic and triple-logarithmic strong tracking
(Theorem~\ref{thm:separation}). We then extend this separation uniformly over
the full Euclidean query ball (Sec.~\ref{sec:ball}) and to slowly growing
dictionaries (Sec.~\ref{sec:uniform}), isolate the underlying clocked
additive-counting theorem (Sec.~\ref{sec:auxcount}), and contrast all-prefix
tracking with terminal accuracy (Sec.~\ref{sec:terminal}).

Recall from Sec.~\ref{sec:introduction} the regularized triple logarithm
\[
g(x)=1+\log\big(1+\log(1+\log(1+x))\big)\qquad (x\ge0).
\]

\begin{theorem}[Finite-horizon strong-tracking separation]
\label{thm:separation}
Consider the orthogonal cyclic family with \(w=m+1\), a free clock, and
worst-case retained bits. Let \(0<\eta\le1/256\), \(0<\delta<1/2\), and
\(\Lambda=\min\{L,H\}\). If \(H=0\), both complexities are zero. For
\(L,H\ge1\) and fixed \(m,\eta,\delta\), the optimal deterministic and
randomized strong-tracking complexities are
\begin{align}
 B_{\rm det}^*&=\Theta\big(m\log(1+\Lambda)\big),\nonumber\\
 B_{\rm rand}^*&=\Theta\big(mg(\Lambda)\big).
\label{eq:separation}
\end{align}
The same rates hold for the dyadic score variant of Lemma~\ref{lem:embedding}.
The lower bounds hold on oblivious inputs, while the upper bounds hold also
for predictable adaptive inputs. For varying parameters,
Theorems~\ref{thm:randomcap} and~\ref{thm:repeated} supply the explicit
randomized bounds, and the deterministic rate is
\(\Theta(m\log(1+\min\{L,H/\eta\}))\) whenever \(\ell\ge3m\) (with \(\ell\)
as in \eqref{eq:ell}).
\end{theorem}
\begin{proof}
For the deterministic lower bound when \(\ell\ge3m\), test the strong tracker
at the intermediate checkpoint \(t=m\ell\): all \(\ell\) rounds preceding the
checkpoint are active and \(m\ell\le w\ell\), so Theorem~\ref{thm:matched}
applies directly (keeping the declared horizon \(T=mL\) fixed and extending
the stream with public zeros after \(m\ell\)). Theorem~\ref{thm:saturation}
provides the matching upper bound. At fixed \(m,\eta\), any bounded values of
\(\Lambda\) outside \(\ell\ge3m\) are covered by Lemma~\ref{lem:packing} and
Theorem~\ref{thm:saturation}.

For the randomized upper bound, \(w=\Theta(m)\) gives
\(T_{\rm eff}/m=\Theta_\eta(\Lambda)\), so Theorem~\ref{thm:randomcap} yields
\(O(mg(\Lambda))\) at fixed \(m,\eta,\delta\). For the randomized lower bound,
note that \(K_H=\min\{\lfloor L/2\rfloor,H\}\) is within a constant factor of
\(\Lambda\) whenever \(L\ge2\). For sufficiently large \(\Lambda\), the
explicit choice \eqref{eq:explicitn} and Theorem~\ref{thm:repeated} give
\(\Omega(m\log\log\log\Lambda)\); for the remaining bounded values of
\(\Lambda\) (including \(L=1\)), Lemma~\ref{lem:packing} gives
\(m+\log(1-\delta)=\Omega_{m,\delta}(m)\). All four bounds use the same
physical metric \(d_H\).
\end{proof}

\subsection{Uniform tracking on a continuous query ball}
\label{sec:ball}

So far, our upper bounds evaluated accuracy only at the \(m\) axis probes
\(\rho e_i\). We now show that the same retained-bit rates hold uniformly over
the entire Euclidean query ball \(\Q_\rho=\{q\in\R^m:\norm q_2\le\rho\}\),
while keeping the finite public key dictionary \(\{0,e_1,\ldots,e_m\}\) for
both history and suffixes. Because every probe \(\rho e_i\) lies in \(\Q_\rho\),
all grid lower bounds transfer immediately to \(\Q_\rho\) on the same streams
and physical suffixes. Crucially, the upper bound controls all infinitely many
queries in \(\Q_\rho\) simultaneously from a single population event, with no
union bound over queries.

\begin{corollary}[Continuous query ball]
\label{cor:ball}
The rates of Theorem~\ref{thm:separation} hold unchanged for the uniform
physical distance over \(\Q_\rho\), using the same public finite key
dictionary and free clock. For \(w=m+1\) or its dyadic variant, the ball
admits the deterministic upper bound \(O(m\log(1+\min\{L,H/\eta\}))\) and the
randomized upper bound \eqref{eq:randomcap} with a universal constant in place
of \(c\), where the epoch count \(J_{\rm eff}\) is computed as in
Theorem~\ref{thm:randomcap} from the ball cutoff \(T_{\rm cut}=O(Hm/\eta)\)
for \(H\ge1\) (differing from Theorem~\ref{thm:randomcap}'s \(J_{\rm eff}\) by
at most an additive constant). Both upper bounds hold for predictable adaptive
inputs, and every decoded state is represented by at most \(m+1\) positively
weighted atoms from the public dictionary with weights summing to \(t\).
\end{corollary}

\begin{proof}
\emph{Positive atomic decoding.}
For any \(q\in\Q_\rho\), each zero key contributes weight \(1\) and each key
\(e_i\) contributes \(e^{q_i}\), so
\[
D_t(q)=t+\sum_{i=1}^m(e^{q_i}-1)n_i(t),\qquad N_t(q)=MuD_t(q).
\]
Write \(t=mz+j\) with \(z=\lfloor t/m\rfloor\) and \(0\le j<m\). Through
prefix \(t\), slot \(i\) has appeared exactly
\[
\kappa_i(t)=\left\lfloor\frac{t+m-i}{m}\right\rfloor
       =z+\mathbf1_{\{i\le j\}}
\]
times, so \(0\le n_i(t)\le\kappa_i(t)\) and \(\sum_{i=1}^m\kappa_i(t)=t\).
Clipping any population estimate \(\hat n_i(t)\) onto its public slot
capacity gives \(\tilde n_i(t)=\clip_{[0,\kappa_i(t)]}(\hat n_i(t))\), which
can only reduce coordinate error:
\(|\tilde n_i(t)-n_i(t)|\le|\hat n_i(t)-n_i(t)|\). Setting the zero-key weight
to \(\tilde n_0(t)=t-\sum_{i=1}^m\tilde n_i(t)\ge0\) defines the decoded pair
\begin{equation}
\begin{aligned}
\tilde D_t(q)&=\tilde n_0(t)+\sum_{i=1}^m\tilde n_i(t)e^{q_i},\\
\tilde N_t(q)&=Mu\tilde D_t(q).
\end{aligned}
\label{eq:atomicball}
\end{equation}
The weights are nonnegative and sum to \(t\ge1\); dropping zero weights leaves
between \(1\) and \(m+1\) positive dictionary atoms, yielding a continuous
admissible state on every coin outcome. (Fractional weights represent a
weighted summary measure; physical suffixes still consist of unit tokens.)

\emph{Uniform relative denominator error.}
Globally, both \(D_t\) and \(\tilde D_t\) lie in \([te^{-\rho},te^\rho]\). On
the joint event \eqref{eq:population-event},
\(|\tilde D_t(q)-D_t(q)|=\big|\sum_i(e^{q_i}-1)(\tilde n_i-n_i)\big|\). Using
\(|e^{q_i}-1|\le w-1\) gives a coarse relative error bound of \(3\beta w(w-1)\).
To eliminate the extraneous factor of \(w^2\), define the uniform floor and
coefficient envelope
\begin{align*}
b&=e^{-\rho\min\{1,\sqrt{2/m}\}},\\
\gamma&=\min\!\left\{w-1,\frac{\rho\sqrt m+w-1-\rho}{m}\right\}.
\end{align*}
For every \(t\ge m\), the empirical frequencies \(p_i=n_i(t)/t\) satisfy
\(\max_i p_i\le\lceil t/m\rceil/t\le2/m\) and \(\sum_i p_i\le1\), hence
\(\norm p_2^2\le(\max_i p_i)\sum_i p_i\le\min\{1,2/m\}\). Viewing
\((1-\sum_i p_i,p_1,\ldots,p_m)\) as a probability distribution over
\(\{0,e_1,\ldots,e_m\}\), Jensen's inequality and Cauchy--Schwarz give
\[
D_t(q)/t\ \ge\ \exp(q^\top p)\ \ge\ b
\qquad\text{for all }q\in\Q_\rho,
\]
and the identical bound holds for the clipped decoded weights \(\tilde n_i/t\).
Meanwhile, expanding the exponential series and using
\(\sum_i|q_i|\le\rho\sqrt m\) together with \(\sum_i|q_i|^j\le\rho^j\) for all
integers \(j\ge2\) gives
\(\sum_i|e^{q_i}-1|\le\rho\sqrt m+w-1-\rho\), and hence
\(\sum_i|e^{q_i}-1|\le m\gamma\). Combining the two bounds yields relative
mass error at most \(3\beta\gamma/b\) uniformly over \(\Q_\rho\) on the
single event \eqref{eq:population-event} (with exact counts during the first
round \(t\le m\)). Choosing the largest dyadic
\(\beta\le\min\{1/4,\eta b/(6\gamma)\}\) ensures relative mass error at most
\(\eta/2\) and therefore \(d_{\rm app}(S_t,\tilde S_t)\le M\eta\) by
\eqref{eq:relaxed-rel}. In the moderate-score regime
(\(\rho\le\ln(m+1)+1/4\), \(w\le e^{1/4}(m+1)\)), the elementary inequality
\(\ln(1+m)\le\sqrt m\) implies \(\gamma=O(1)\) and \(b=\Omega(1)\) uniformly
in \(m\), so \(\beta=\Theta(\eta)\) uniformly. (If \(\rho=0\), the exact mass
is publicly \(t\).)

\emph{Public zero-key cutoff and bit bounds.}
After the cutoff, decode using a single zero-key atom of weight \(t\) and
value \(Mu\) (denominator \(t\)). Whenever \(t\ge m\), both \(D_t(q)\) and
\(t\) are at least \(bt\) (since \(b\le1\)), and every \(H\)-token suffix has
mass \(s\le Hw\), so each suffix fraction is at most \(Hw/(bt)\).
Theorem~\ref{thm:geometry} therefore bounds the physical error by
\(2MHw/(bt)\), giving the sufficient public cutoff
\begin{equation}
T_{\rm cut}=\max\{m,\lceil2Hw/(\eta b)\rceil\}
\label{eq:ballcut}
\end{equation}
(using the global floor \(te^{-\rho}\) instead yields the coarser cutoff
\(\lceil2He^{2\rho}/\eta\rceil\)). Set \(T_{\rm eff}=\min(T,T_{\rm cut})\).
A deterministic tracker simply stores exact counts through \(T_{\rm eff}\),
using at most \(\lceil\log(1+\min\{L,\lceil T_{\rm eff}/m\rceil\})\rceil\)
bits per population, and switches to the zero-key atom afterward. A randomized
tracker applies Lemma~\ref{lem:population} with horizon \(U=T_{\rm eff}\), the
dyadic step \(\beta\) above, and the corresponding epoch count
\(J_U=J_{\rm eff}\), switching to the zero-key atom at \(T_{\rm cut}\). For
the moderate-score variants and \(H\ge1\), \eqref{eq:ballcut} gives
\(T_{\rm eff}/m=\Theta_\eta(\min(L,H))\), completing the matching bounds; for
\(H=0\), the public output is exact throughout.
\end{proof}

\parhead{Representation and numerical evaluation.}
The symbolic decoder computes the dyadic atom weights \(\tilde n_i(t)\)
exactly and emits them sequentially. It uses a running sum of
\(O(\log(t+1)+\log(1/\beta))\) scratch bits to produce \(\tilde n_0(t)\).
The slot capacities are public and the weights are computed afresh at every
decode, so the atomic representation adds no retained state.

For numerical mass evaluation, halve the pre-cutoff error budget so that the
atomic relative mass error is at most \(\eta/4\). Put \(b_t=b\) for \(t\ge m\)
and \(b_t=e^{-\rho}\) otherwise. Approximate each kernel weight \(e^{q_i}\)
by a nonnegative dyadic within certified absolute error \(\eta b_t/4\).
Exact summation against the weights of total \(t\) adds mass error at most
\(\eta b_t t/4\le(\eta/4)D_t(q)\). The resulting relative mass error is at
most \(\eta/2\), giving relaxed distance at most \(M\eta\) for the associated
constant-output pair. After the cutoff, the public mass \(t\) is exact, and
any certified upper rounding of \(T_{\rm cut}\) suffices. Numerically
evaluating an appended response also requires precision for the suffix sums
and final division. These costs, query precision, and exponentiation use
workspace separate from the retained registers.

\subsection{Uniform bounds with a growing dictionary}
\label{sec:uniform}

Theorem~\ref{thm:separation} treats the dictionary size \(m\) as fixed. To
determine when the randomized strong-tracking rate holds uniformly as \(m\)
grows alongside \(L\) and \(H\), we first generalize Theorem~\ref{thm:repeated}
to any active subset of \(1\le k\le m\) populations and invert the exact
criterion \eqref{eq:exactcriterion}.

Keep the original \(m\)-slot cyclic schedule, score \(w\), and probes, while
filling the \(m-k\) inactive slots with public zero keys.
Lemma~\ref{lem:embedding} yields the identical error bound on every active
coordinate, whereas Lemma~\ref{lem:floor} now acts on the \(k\)-bit alphabet
\(\{0,1\}^k\). Consequently, Theorem~\ref{thm:repeated} holds with \(k\)
replacing \(m\) in both the width bound \(c_0k\log n\) and the failure floor
\(2^{-kn}\), for any \(n\ge\max(3k,n_0)\), on both the probe grid and the
query ball.

Inverting \((1-2^{-kn})^{J'(n)}<1-\delta\) exactly, including integer
rounding, gives a closed-form threshold. Recall \(c_\delta=-\ln(1-\delta)\).
For each \(1\le j<J\), define
\[
U_{k,j}=\min\left\{2^{J-j-1},\;
\left\lceil\frac{-\log(1-e^{-c_\delta/j})}{k}\right\rceil-1\right\}.
\]
The largest admissible \(n\) for a given \(k\) is
\(n_k=\max_{1\le j<J}U_{k,j}\), provided \(n_k\ge\max(3k,n_0)\): indeed,
\(J'(n)\ge j\) holds if and only if \(n\le2^{J-j-1}\), and for that \(j\) the
strict probability test holds if and only if
\(kn<-\log(1-e^{-c_\delta/j})\); taking \(j=J'(n)\) recovers the full
criterion. For \(H\ge1\), the resulting explicit lower bound is the maximum of
the binary packing bound \(m+\log(1-\delta)\) and all surviving terms
\(c_0k\log n_k\) (for \(J\le1\), no repeated-epoch terms survive).

\begin{corollary}[Uniform randomized matching]
\label{cor:uniform}
In the setting of Theorem~\ref{thm:separation} with fixed
\(0<\eta\le1/256\) and \(0<\delta<1/2\), let \(J=1+\lfloor\log K_H\rfloor\) be
as in Theorem~\ref{thm:repeated}, suppose \(J\ge2\), and put \(X=\log J\).
For a sufficiently large universal constant \(C\), whenever
\(X\ge C m\max(m,n_0)\), the randomized strong-tracking retained complexity is
\[
\Theta_{\eta,\delta}\big(m[1+\log\log J]\big),
\]
with implied constants uniform in \(m,L,H\). This holds on both the probe grid
and the Euclidean query ball, and for the dyadic score variant.
\end{corollary}
\begin{proof}
Take \(C\ge16\) and set \(n=\lfloor X/(2m)\rfloor\). Since
\(X/(2m)\ge8\max(m,n_0)\ge8\), we have
\(n\ge X/(4m)\ge\max(3m,n_0)\) and \(2n\le X\). For \(X\ge16\), the number of
excluded early scales is at most \(\lceil\log X\rceil\le J/2\), so
\(J'(n)\ge J/2\). Because \(mn\le X/2=\tfrac12\log J\), the failure exponent
satisfies \(J'(n)2^{-mn}\ge\sqrt J/2\ge128>\ln2>c_\delta\). Finally,
\(m\le\sqrt{X/C}\) with \(C\ge16\) implies \(n\ge X/(4m)\ge\sqrt X\), so
\(\log n\ge\tfrac12\log X\ge\tfrac25(1+\log X)\) (as \(X\ge16\)), and
Theorem~\ref{thm:repeated} yields the uniform lower bound. For the upper
bound, \(J_{\rm eff}=O_\eta(J+1)\) on both domains and \(m\le X\le J\), so
\(\log\log(2mJ_{\rm eff}/\delta)=O_{\eta,\delta}(1+\log X)\).
\end{proof}

Since \(J=\Theta(\log(1+\Lambda))\) for growing \(\Lambda\),
Corollary~\ref{cor:uniform} covers dictionaries growing up to
\(m=O(\sqrt{\log\log\Lambda})\) with sufficiently small implied constant and
\(X\ge Cmn_0\). Beyond that threshold, setting
\(k=\min\{m,\lfloor\sqrt{X/C}\rfloor\}\) whenever \(X\ge Ck\max(k,n_0)\)
yields the maximum of binary packing and \(\Omega(k[1+\log X])\). Closing the
remaining gap for faster-growing dictionaries---such as \(m\) growing as a fixed
power of \(\log\Lambda\)---remains open.

\subsection{Clocked additive population tracking}
\label{sec:auxcount}

Stripping away the attention kernel isolates a standalone streaming-counting
characterization that explains the core separation---and directly pins down the
memory required by variable-value attention at zero suffix horizon.

Consider a stream of binary vectors \(x_t\in\{0,1\}^m\) arriving one vector
per round for \(1\le t\le T_{\rm c}\), under a free exact clock, fresh private
coins, read-only decoding, and no access to earlier outputs. We require joint
all-prefix additive accuracy
\(\norm{\hat c_t-\sum_{j\le t}x_j}_\infty\le\alpha t\) for all
\(1\le t\le T_{\rm c}\) with probability at least \(1-\delta\), counting only
worst-case retained bits.

\begin{theorem}[Additive population tracking]
\label{thm:auxcount}
For fixed \(m\), \(0<\alpha\le1/16\), and \(0<\delta<1/2\), the optimal
deterministic and randomized retained-bit complexities are
\(\Theta(m\log(1+T_{\rm c}))\) and \(\Theta(mg(T_{\rm c}))\), respectively.
\end{theorem}
\begin{proof}
Exact counters supply the deterministic upper bound; for the deterministic
lower bound, apply Wang's width theorem~\cite{wang} at round \(T_{\rm c}\)
when \(T_{\rm c}\ge\max(3m,n_0)\) and use the \(2^m\) distinct first-round
vectors for smaller \(T_{\rm c}\). For the randomized upper bound, apply
Lemma~\ref{lem:population} with horizon \(U=mT_{\rm c}\) and dyadic step
\(\beta\in(\alpha/6,\alpha/3]\), processing the \(m\) coordinates of each
vector in fixed order using a temporary scratch slot index and decoding after
each complete vector; this uses at most \(1+\lfloor\log T_{\rm c}\rfloor\)
dyadic scales and achieves error at most \(3\beta t\le\alpha t\).

For the randomized lower bound, embed an \(n\)-step counting instance in each
dyadic epoch \((R,2R]\) by repeating each short input vector
\(r=\lfloor R/n\rfloor\) times and padding the remaining \(R-rn\) rounds with
zero vectors. Subtracting the fixed pre-epoch counts at \(t=2R\) and dividing
by \(r\) gives count error at most \(2\alpha R/r\le4\alpha n<n/3\) (since
\(\alpha\le1/16\)). Applying Lemma~\ref{lem:floor} and the conditional product
recursion of Theorem~\ref{thm:repeated} with \(\lfloor T_{\rm c}/2\rfloor\) in
place of \(K_H\) yields \(\Omega(m\log\log\log T_{\rm c})\) for growing
\(T_{\rm c}\) at fixed \(m,\delta\). For bounded \(T_{\rm c}\), the \(2^m\)
first-round vectors have disjoint accuracy boxes, giving
\(B\ge m+\log(1-\delta)\) by the state-counting argument of
Lemma~\ref{lem:packing}.
\end{proof}

\parhead{Variable historical values at zero suffix horizon.}
To see why saturation fails when historical values vary, take all keys equal
to \(0\) and scalar values \(v_j\in\{0,M\}\). At \(H=0\), the only permitted
suffix is empty, so the true output is \(Mc_t/t\), where \(c_t\) counts tokens
with value \(M\). Scaling any decoded output by \(t/M\) yields a count
estimate with additive error at most \(\eta t\); conversely, clipping a count
estimate \(\hat c_t\) to \([0,t]\) and decoding \(D=t,\ N=M\hat c_t\) attains
output error \(M\eta\). Theorem~\ref{thm:auxcount} (with \(m=1\) and
\(\alpha=\eta\)) therefore gives \(\Theta(\log(1+T))\) deterministic and
\(\Theta(g(T))\) randomized strong-tracking memory for \(0<\eta\le1/16\) and
fixed confidence. Unlike constant-output histories, variable historical values
expose a population proportion already at the empty suffix, so stream length
remains essential even at \(H=0\).

\subsection{Terminal accuracy}
\label{sec:terminal}

All-prefix strong tracking behaves very differently from \emph{terminal}
accuracy, where the decoder is evaluated only once at the declared stream end
\(T=mL\).

For randomized terminal tracking with a free clock and \(a\le cm\)
(\(c\ge1\)), choose \(\beta\) as in Theorem~\ref{thm:epoch} (or
Corollary~\ref{cor:ball} on the query ball) and subsample the entire stream at
a single fixed rate. Specifically, set
\(K=\lceil4\beta^{-2}\ln(2m/\delta)\rceil\), take \(p=1\) if \(L\le K\), and
take \(p=2^{-\lfloor\log(L/K)\rfloor}\) otherwise, so \(pL\in[K,2K)\) whenever
\(L>K\). Capping each population's sample counter \(Y_i\) at
\(\min(L,\lceil2pL\rceil)\) uses
\[
O\!\left(m\log\big(2+\min\{L,\beta^{-2}\ln(2m/\delta)\}\big)\right)
\]
retained bits. Applying the maximal bound \eqref{eq:epoch-tail} over the \(L\)
slots of each population with a union bound ensures that every sample count
stays below its cap with probability at least \(1-\delta\), and clipping
\(Y_i/p\) to \([0,L]\) achieves additive count error at most \(\beta L\)---which
suffices even under the relaxed metric \(d_{\rm app}\) (and over \(\Q_\rho\)
using Corollary~\ref{cor:ball}'s atomic decoder).

In the common-dictionary setting of Theorem~\ref{thm:separation}
(\(0<\eta\le1/256\), \(0<\delta<1/2\)), two sharply contrasting regimes emerge
at terminal time:
\begin{itemize}
\item \emph{Full count scale (\(H\ge L\ge3m\)).}
  The deterministic terminal rate remains \(\Theta(m\log(L+1))\) by
  Theorem~\ref{thm:matched}, whereas the randomized terminal rate drops to the
  horizon-independent \(\Theta(m)\) at fixed \(m,\eta,\delta\) by
  single-interval sampling and Lemma~\ref{lem:packing}. Both rates extend to
  \(\Q_\rho\) via the same probe lower bounds, exact counts, and uniform
  sampling.
\item \emph{Short suffix budget.}
  On the probe grid when \(Hw\le T\), threshold \eqref{eq:zero} characterizes
  \emph{randomized} zero-bit terminal accuracy for every \(\delta<1/2\) as
  well: strictly below \eqref{eq:zero}, the minimum- and maximum-mass endpoint
  histories of Proposition~\ref{prop:radius} have disjoint accuracy balls, so
  no single zero-bit decoder distribution can hit both with probability above
  \(1/2\). In particular, \(T\ge2Hw/\eta\) on the grid and
  \(T\ge T_{\rm cut}\) from \eqref{eq:ballcut} on the ball permit zero
  terminal bits. Along any sequence with \(H\to\infty\) and \(L/H\to\infty\)
  at fixed parameters, both strong-tracking costs grow unboundedly even though
  both terminal complexities are zero.
\end{itemize}

\section{Complexity Regimes and Related Work}
\label{sec:related}

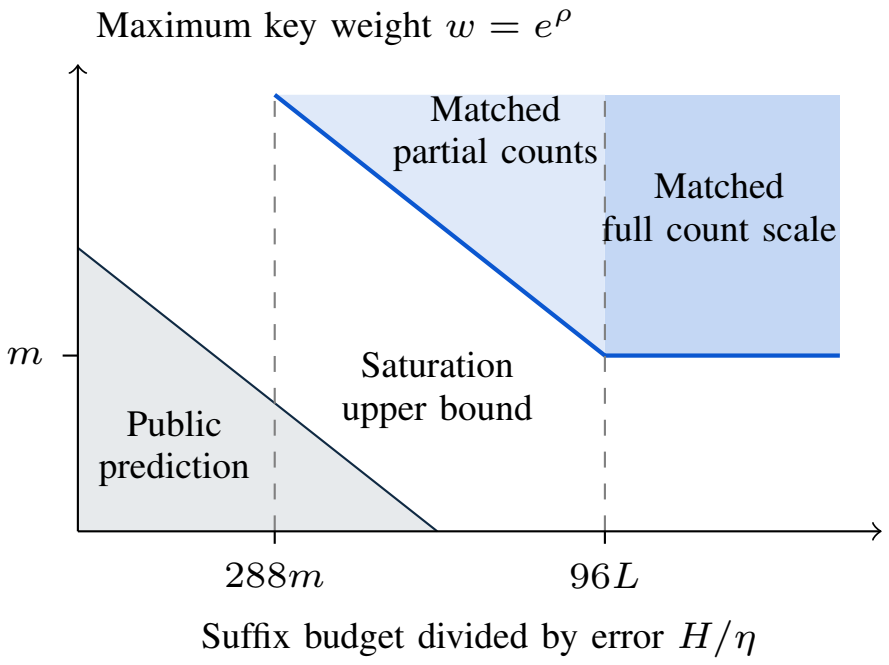
\begin{figure}[t]
\centering
\begin{tikzpicture}[x=0.84cm,y=0.75cm, every node/.style={font=\scriptsize}]
  \fill[primary!10] (0,0) -- (2.83,0) -- (0,2.50) -- cycle;
  \fill[accent!13] (1.55,3.85) -- (4.15,1.55) -- (4.15,3.85) -- cycle;
  \fill[accent!24] (4.15,1.55) rectangle (6.00,3.85);
  \draw[primary] (0,2.50) -- (2.83,0);
  \draw[accent,thick] (1.55,3.85) -- (4.15,1.55) -- (6.00,1.55);
  \draw[gray,dashed] (1.55,0) -- (1.55,3.85);
  \draw[gray,dashed] (4.15,0) -- (4.15,3.85);
  \draw[->] (0,0) -- (6.33,0);
  \draw[->] (0,0) -- (0,4.12);
  \draw (1.55,0) -- (1.55,-0.11) node[below] {\(288m\)};
  \draw (4.15,0) -- (4.15,-0.11) node[below] {\(96L\)};
  \draw (0,1.55) -- (-0.12,1.55) node[left] {\(m\)};
  \node[above right] at (0,4.12) {Maximum key weight \(w=e^\rho\)};
  \node[below] at (3.16,-0.62) {Suffix budget divided by error \(H/\eta\)};
  \node[align=center] at (0.76,0.73) {Public\\prediction};
  \node[align=center] at (3.29,3.51) {Matched\\partial counts};
  \node[align=center] at (5.05,2.86) {Matched\\full count scale};
  \node[align=center] at (2.83,1.25) {Saturation\\upper bound};
\end{tikzpicture}
\caption{Schematic deterministic terminal regimes on the orthogonal
probe grid. Both axes represent logarithmic scales. Assume \(L>3m\).
The lower boundary uses the sufficient public-prediction condition
\(Hw\le \eta T/2\). The upper boundary uses \(T\le w\ell\) and
\(\ell\ge3m\), with integer rounding in \eqref{eq:ell}.}
\label{fig:phase}
\end{figure}

\begin{figure}[t]
\centering
\begin{tikzpicture}[x=0.95cm,y=0.65cm, every node/.style={font=\scriptsize}]
  \fill[primary!8] (0,0) rectangle (2,3.5);
  \fill[accent!8] (4.25,0) rectangle (6.0,3.5);
  \draw[gray,dashed] (2,0) -- (2,3.5);
  \draw[gray,dashed] (4.25,0) -- (4.25,3.5);
  \draw[->] (0,0) -- (6.3,0) node[right] {Suffix length \(H\)};
  \draw[->] (0,0) -- (0,3.72) node[above right] {Retained bits (schematic)};
  \draw[primary,thick] (0.28,0.68) -- (4.25,2.94) -- (5.9,2.94);
  \draw[accent,thick] (0.28,0.39) to[out=28,in=185] (4.25,1.24)
     -- (5.9,1.24);
  \node[above,align=center,primary,inner sep=1pt] at (3.13,2.89)
    {Deterministic\\\(\Theta(m\log(1+H))\)};
  \node[below,align=center,accent,inner sep=1pt] at (3.10,1.01)
    {Randomized\\\(\Theta(mg(H))\)};
  \node[align=center] at (1.07,2.96) {Zero terminal\\bits};
  \node[align=center] at (5.12,2.1) {Full count\\scale};
  \node[below] at (1.95,0) {\(\eta bT/(2w)\)};
  \node[below] at (4.25,0) {\(L\)};
\end{tikzpicture}
\caption{Grid and query-ball rates at fixed \(m,\eta,\delta\) with
\(L\ge3m\). The schematic labels give the strong-tracking rates for
\(1\le H\le L\). Both rates level off at \(H=L\). The left region
uses the sufficient ball cutoff
\eqref{eq:ballcut} and gives zero terminal bits on both domains.
For \(H\ge L\), deterministic terminal memory is logarithmic and
randomized terminal memory is horizon-independent. At \(H=0\)
all modes on this constant-output family use zero bits.}
\label{fig:clocked-phase}
\end{figure}
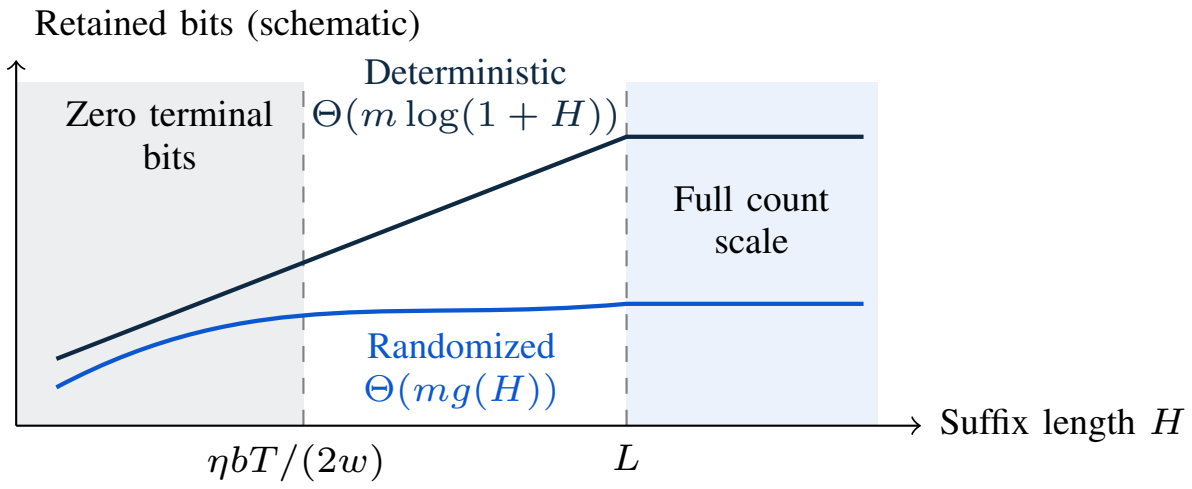

\begin{table*}[t]
\caption{Retained-bit regimes on the probe grid and query ball
(\(\ell=\min\{L,\lfloor H/(96\eta)\rfloor\}\), \(T=mL\), \(w\ge2\);
matched deterministic grid rows take \(0<\eta\le1/128\), while
common-dictionary and randomized rows take \(0<\eta\le1/256\),
\(0<\delta<1/2\), with \(J\) from Theorem~\ref{thm:repeated}).}
\label{tab:regimes}
\centering
\footnotesize
\renewcommand{\arraystretch}{1.12}
\begin{tabular}{@{}L{29mm} L{76mm} L{\dimexpr\textwidth-105mm-4\tabcolsep\relax}@{}}
\toprule
Regime & Conditions & Retained memory and model \\
\midrule
Public prediction &
Orthogonal grid, \(Hw\le T\), and \(\eta\) satisfies \eqref{eq:zero}. &
Exactly zero bits for terminal accuracy. \\
Saturating memory &
Orthogonal grid, \(w\ge2\). &
\(O(m\log(1+\min\{L,H/\eta\}))\) with a free clock or declared terminal time. \\
Partial observation &
Orthogonal grid, \(3m\le\ell<L,\ T\le w\ell\). &
Deterministic terminal \(\Theta(m\log(1+\ell))\) with a free clock. \\
Full count scale &
Orthogonal grid, \(\ell=L\ge3m,\ w\ge\max\{2,m\}\). &
\(\Theta(m\log(L+1))\) deterministically under the same model. \\
Low-coherence probes &
\(3m\le\ell,\ T\le w\ell,\ e^{(1-\mu)\rho}\ge8m\).
If \(\rho=O(\log(1+\ell))\), the upper bound matches. &
\(\Omega(m\log(1+\ell))\) deterministically, with \(d_k=O(\log(m+1))\) for fixed \(\mu\). \\
Clocked strong tracking &
Grid or ball, \(w=m+1\), fixed \(m,\eta,\delta\),
\(\Lambda=\min\{L,H\}\ge1\). &
Deterministic \(\Theta(m\log(1+\Lambda))\), randomized \(\Theta(mg(\Lambda))\). \\
Growing dictionary &
Grid or ball with fixed \(\eta,\delta\) and
\(\log J\ge C m\max(m,n_0)\). &
Randomized tracking \(\Theta(m[1+\log\log J])\) uniformly in \(m,L,H\). \\
Remaining randomized regime &
Grid or ball beyond the sufficient scale condition. &
Binary and active-subset lower bounds in Sec.~\ref{sec:uniform}
and the cutoff-based upper bound. Matching in general is open. \\
Clocked terminal accuracy &
Grid or ball on the common dictionary, fixed parameters.
Public cutoff \eqref{eq:ballcut}, full count scale at \(H\ge L\ge3m\). &
Zero bits at cutoff. At full count scale, deterministic
\(\Theta(m\log(L+1))\), randomized \(\Theta(m)\). \\
\bottomrule
\end{tabular}
\end{table*}

Figures~\ref{fig:phase} and~\ref{fig:clocked-phase} illustrate how the
retained-bit regimes depend on key selectivity \(w\) and suffix horizon \(H\).
In Fig.~\ref{fig:phase}, increasing \(w\) increases suffix mass per token and
reduces the active rounds needed for \(T\le w\ell\); Fig.~\ref{fig:clocked-phase}
contrasts strong tracking with terminal accuracy at \(w=m+1\), while
Table~\ref{tab:regimes} summarizes all parameter regimes, including
low-coherence probes. We conclude by positioning our results within the
approximate-counting and streaming-attention literature.

\parhead{Approximate counting and randomized tracking.}
Ajtai et al.\ prove a deterministic lower bound with an external timer for
relative binary counting~\cite[Thm.~1.11]{ajtaitimer}, while Wang's
rectangle-growth proof bounds the width of deterministic layered branching
programs for terminal parallel counting~\cite{wang}. Our randomized lower
bound lifts Wang's deterministic obstruction through the uniform conditional
failure floor of Lemma~\ref{lem:floor}. The sequential amplification strategy
follows B{\l}asiok's tracking lower bound for distinct elements, which embeds
independent hard inputs across geometric scales and conditions on earlier
successes~\cite[Sec.~7]{blasiok}. Here each epoch embeds repeated binary count
vectors against a width obstruction, and the attention reduction extracts
counts via two physical suffix tests; sequential deadlines yield the
conditional product bound directly, whereas general query direct-product
theorems permit simultaneous work across multiple inputs before reporting
answers~\cite{drucker}.

For autonomous relative counting without an external clock, Nelson and Yu give
sharp single-counter high-confidence bounds~\cite[Thms.~1.2 and~3.1]{nelsonyu},
Aden-Ali et al.\ analyze the amortized space of maintaining multiple relative
counters~\cite{adenali}, and Dingyu Wang studies relative Euclidean
mean-squared error for vector counters~\cite{dingyuwang}. By contrast, our
public clock supplies a known elapsed-time denominator for per-population
additive error. Related streaming models include heavy-hitter algorithms with
additive frequency tolerances and adaptive sampling rates~\cite{bdw},
simultaneous all-prefix tracking for frequency moments and linear
sketches~\cite{huangtaiyi}, and reproducible pseudodeterministic
counting~\cite{pseudocount}. Theorem~\ref{thm:auxcount} isolates our clocked
additive-tracking characterization; the attention theorems additionally couple
this mechanism with attainable suffix masses (for lower bounds) and the public
saturation cutoff (for upper bounds).

\parhead{Attention, cache compaction, and kernel density estimation.}
When \(H=0\), the empty suffix reduces our metric to present-time normalized
attention; in that setting, Haris and Onak use selective queries to prove
compression barriers that recover information stored in token
values~\cite[Thms.~6 and~8]{haris}. Closer to our denominator-observability
view, Chen et al.\ study relative softmax kernel density estimation (KDE) with
a pointwise guarantee and establish randomized terminal lower bounds via
one-way \textsc{Index} with side
information~\cite[Sec.~5.2 and Sec.~6.2]{tightstream}. Relative denominator
accuracy automatically certifies append accuracy on the constant-output
family. Conversely, Theorem~\ref{thm:inverse} quantifies how much relative
mass accuracy can be extracted from a physical \(d_H\) guarantee: at probe
\(i\), the extractable relative error is at most
\(\eta(U_i+s_i)^2/(s_iD_i)\), which is \(O(\eta)\) when \(s_i\) and \(U_i\)
are comparable to \(D_i\), but can blow up when \(s_{\max}\ll D_i\). To see
that the two objectives separate strictly even at a common terminal time on a
constant-output family, fix the orthogonal grid with \(w-1=m\) and terminal
counts in \(\{0,L\}^m\). The resulting probe masses \(T\) and \(2T\) force
\(\Omega(m)\) randomized retained bits for simultaneous relative KDE at any
tolerance \(\tau<1/3\) (since \([(1-\tau)T,(1+\tau)T]\) and
\([2(1-\tau)T,2(1+\tau)T]\) are disjoint) by binary-vector packing, whereas
sufficiently small \(H\) satisfies \eqref{eq:zero} and requires zero retained
bits for physical continuation error.

Finally, Attention Matching empirically fits a compact key--value cache to
reproduce both normalized attention and partition mass on reference
queries~\cite{attentionmatching}. Our metric \(d_H\) complements that
objective by quantifying worst-case continuation error over a query domain and
common physical suffixes, clarifying precisely when a finite suffix budget
renders partition-mass discrepancies immaterial.

\section{Conclusion}
\label{sec:conclusion}

The physical suffix horizon governs when a constant-output history's hidden
partition mass becomes observable. On the moderate-score cyclic dictionary,
the logarithmic deterministic and triple-logarithmic randomized strong-tracking
laws hold uniformly over a Euclidean query ball, with positive atomic decoding
on the original keys. The randomized characterization extends uniformly to the
slow-growth dictionary regime of Corollary~\ref{cor:uniform}, and both
strong-tracking costs can grow unboundedly even along regimes where terminal
decoding requires zero bits.

\parhead{Scope and open problems.}
Our continuous query-ball extension assumes a finite public key dictionary and
constant historical values; as shown in Sec.~\ref{sec:auxcount}, saturation
can fail with variable values already at \(H=0\). Characterizing arbitrary
historical key domains and faster-growing dictionaries beyond
Corollary~\ref{cor:uniform} remains open. Throughout, our bit rates count
worst-case retained state with a free exact clock (separately from arithmetic
scratch and output precision) under common external continuations; closed-loop
autoregressive fidelity, GPU memory layout, and inference throughput lie
outside the present theoretical scope.

\appendices

\section{Finite-Instance Checks}
\label{app:verification}

To accompany the proofs, exact rational and numerical scripts checked small
finite instances of the key reductions and constructions. Exhaustive averaging
over all \(16{,}384\) frozen transition and decoder maps reproduced the exact
two-state, three-layer kernel output laws across all input words and starting
states (Lemma~\ref{lem:floor}). A four-epoch example with a history-dependent
decoder attained joint success probability \(937/4096\le(7/8)^4\)
(Theorem~\ref{thm:repeated}). Exact arithmetic further verified epoch
eligibility counts, strict probability thresholds, cyclic slot capacities on
\(16{,}416\) prefixes (\(t\ge0\)), and total atomic weight conservation on all
\(16{,}384\) nonempty prefixes (Corollaries~\ref{cor:ball}
and~\ref{cor:uniform}), while numerical stress tests verified negative query
scores and both cutoffs under the zero-key decoder.

\parhead{Reproducibility.}
The \href{https://github.com/openkedge/pdds/tree/08cbac04e02f1d773cef7f873a097b9937979aaa/attention-streaming-complexity}{verification scripts and commands}
are pinned to a public revision of \texttt{openkedge/pdds}. The source archive also
includes the four scripts as ancillary files. They use the Python standard
library and check finite instances of the constructions and reductions.

\bibliographystyle{ieeetr}
\bibliography{CAST2_references}

\end{document}